\PassOptionsToPackage{unicode}{hyperref}
\PassOptionsToPackage{table}{xcolor}
\documentclass[a4paper,11pt]{article}

\usepackage{iftex}
\ifPDFTeX
  \usepackage[T1]{fontenc}
  \usepackage[utf8]{inputenc}
  \usepackage{textcomp}
  \usepackage{newtxtext,newtxmath}
  \DeclareUnicodeCharacter{2030}{\textperthousand}
  \DeclareUnicodeCharacter{2265}{\ensuremath{\geq}}
\else
  \usepackage{unicode-math}
  \defaultfontfeatures{Scale=MatchLowercase}
  \defaultfontfeatures[\rmfamily]{Ligatures=TeX,Scale=1}
\fi
\IfFileExists{upquote.sty}{\usepackage{upquote}}{}
\IfFileExists{microtype.sty}{%
  \usepackage{microtype}
  \UseMicrotypeSet[protrusion]{basicmath}
}{}

\usepackage[margin=2.54cm]{geometry}
\usepackage{parskip}
\usepackage{amsmath}
\usepackage{siunitx}

\usepackage{xcolor}
\usepackage{colortbl}
\usepackage{booktabs}
\usepackage{longtable}
\usepackage{array}
\usepackage{calc}

\definecolor{best}{HTML}{A9D08E}
\definecolor{secondbest}{HTML}{E2EFDA}
\definecolor{thirdbest}{HTML}{FFF2CC}

\usepackage{graphicx}
\usepackage[labelsep=colon]{caption}
\usepackage{natbib}
\usepackage[hyphens]{url}
\usepackage{hyperref}
\usepackage{bookmark}
\hypersetup{
  pdftitle={The Effects of Alcohol Intoxication on E-scooter Riding Performance},
  hidelinks
}

\usepackage{authblk}
\providecommand{\keywords}[1]{%
  \begin{quote}
  \small\textbf{\textit{Keywords---}} #1
  \end{quote}
}

\title{The Effects of Alcohol Intoxication on E-Scooter\\Riding Performance}

\author[1]{Alexander Rasch\thanks{Corresponding author: alexander.rasch@chalmers.se}}
\author[1]{Ali Mohammadi}
\author[2,3]{Andrea de Bejczy}
\author[1]{Tianyou Li}
\author[1]{Marco Dozza}

\affil[1]{Chalmers University of Technology, Gothenburg, Sweden}
\affil[2]{University of Gothenburg, Sweden}
\affil[3]{Sahlgrenska University Hospital, Gothenburg, Sweden}

\date{\today}

\begin{document}
\maketitle

\begin{abstract}\label{abstract}
Alcohol intoxication is assumed to be a major contributing factor behind
crashes, injuries, and fatalities among e-scooter riders. However,
little is known about how exactly alcohol affects rider behavior that
may lead to such crashes. Such knowledge may help prevent crashes, for
example, by enabling smart technology that could be installed on
e-scooters to detect a drunk rider and react appropriately. While a
limited number of studies have shown how alcohol degrades cycling
performance, drunk riding of e-scooters has not yet received the same
level of attention. In this work, we present data from a
treadmill experiment with an e-scooter and 19 participants who were
intoxicated from sober to a target blood alcohol concentration of 0.5‰
and 0.8‰. Participants and vehicle were equipped with motion capture,
eye-tracking, and inertial measurement units (IMUs). Results showed that
alcohol intoxication was associated with performance impairment, across
the whole perception-action chain, most pronounced at the highest level
tested (0.8‰): steer and roll instability was measurable from the IMUs,
while saccades became slower and riders spent less time looking at
obstacles. Furthermore, variability in line-positioning increased, and
consistency in obstacle-avoidance decreased. However, inter-individual
differences existed, with some individuals seemingly performing better
at the intermediate level, and perceived performance did not always
match observed performance. A first exploratory intoxication classifier
showed that integrating multiple modalities can increase detection
accuracy. The knowledge and data from this study can be used to devise
data-driven technology to detect and prevent intoxicated riding of
e-scooters.
\end{abstract}


\section{Introduction}\label{introduction}

Shared and privately owned e-scooters have rapidly become a common mode
of urban transport, and alcohol plays a prominent role in their crashes.
Emergency-department studies consistently report that a large share of
injured e-scooter riders had been drinking. In Stockholm, alcohol was
documented for 28\% of the riders treated in 2019--2020 \citep{Andersson2023a}.
In a later prospective study with breath testing at a Stockholm
emergency department, 42.9\% of the tested riders were positive, and
alcohol was involved in 63\% of the cases presenting at night
(22:00--05:59) compared with 22\% of those presenting during the rest of
the day \citep{Liu2025a}. In Oslo, injured e-scooter riders were more
often intoxicated than injured cyclists, particularly at night
\citep{Stray2022}. Alcohol involvement is also associated with more
injuries to the head and face \citep{Andersson2023a, Liu2025a}, while only about
one in ten injured riders wears a helmet. The problem extends to the
most severe outcomes: of the 18 e-scooter riders killed in Sweden
between 2016 and 2024, 44\% were under the influence of alcohol,
compared with 27\% of the e-bike riders and 13\% of the cyclists killed
in the same period \citep{Pai2026}.

Alcohol (ethanol) is a central nervous system depressant that is rapidly
absorbed from the gastrointestinal tract and affects the brain mainly by
enhancing inhibitory and suppressing excitatory neurotransmission
\citep{Davis2001}. The resulting impairment is dose-dependent and spans the
functions that riding relies on: perception, decision-making, and motor
control (see \citet{GARRISSON2021106052} and \cite{Zube2024}, for an overview). Oculomotor
control is affected already at low concentrations: ocular tracking and
visual motion processing are measurably degraded at BACs as low as
0.15‰, well below common legal limits \citep{tyson2021dose}, and slower
saccades have been reported in eye-tracking studies of driving under the
influence \citep{Ahlstrom2025}. Alcohol further disturbs human sensory
orientation and postural control, increasing body sway; notably, lateral
body control is more affected than longitudinal control \citep{Modig2013}.
For a rider standing on a narrow, single-track vehicle that must be
balanced continuously through steering and body movements, such deficits
are directly relevant to safety. In car driving, the behavioral
consequences are well established: lane-keeping variability, expressed
as the SD of lateral position, increases with BAC \citep{louwerens1987relationship}. In
addition, individuals differ in how aware they are of their own
performance degradation \citep{Andersson2023}, so intoxicated riders may not
recognize that they are impaired.

So far, the problem has mainly been addressed through legislation and
restrictions on use. Legal limits differ considerably between countries.
Several countries apply a BAC limit to e-scooter riders, as they do to
drivers of motor vehicles: for example, 0.2‰ in Norway, 0.5‰ in Germany,
Denmark, and France, and 0.8‰ in Austria \citep{evz2025escooter}. In Sweden, by
contrast, there is no fixed BAC limit for e-scooter riders; the law only
requires that the rider be able to operate the vehicle safely. Because
such rules are difficult to enforce, several cities have restricted the
availability of rental e-scooters at night. In Helsinki, a ban on rental
e-scooters on weekend nights, combined with lower speed limits, reduced
injury incidence by 50\%, from 19 to 9 injuries per 100,000 rides
\citep{10.1001/jamanetworkopen.2023.41194}. Such restrictions, however, affect sober and intoxicated
riders alike and do not apply to privately owned e-scooters, which
accounted for most of the alcohol-related e-scooter fatalities in Sweden
\citep{Pai2026}.

Technical countermeasures that prevent or detect impaired riding exist
or are emerging for motor vehicles, but not for micromobility. Alcohol
interlocks, which require a breath sample before the vehicle can be
started, are used in, e.g., buses, but are hardly feasible on a small,
shared e-scooter. For passenger cars, camera-based driver monitoring
systems are being extended toward impairment detection: from 2026, Euro
NCAP gives additional credit to technologies that can identify signs of
alcohol or drug impairment \citep{euroncap2026driverengagement}. No comparable solution is
available for e-scooters. Developing a feasible solution for
micromobility vehicles requires knowledge about manifestation of
intoxication signals measurable on the e-scooter or from the surrounding
infrastructure.

Most research on intoxicated micromobility has been done for bicycle
riding. \citet{Hartung2015} conducted a test-track experiment with
alcohol-intoxicated cyclists and showed that significant impairment was
visible from BAC levels of 0.8 g/kg. However, results suggested
inter-individual differences as some highly intoxicated cyclists managed
to ride in a close-to-sober manner. \citet{Andersson2023} conducted a treadmill
experiment with cyclists intoxicated up to a target BAC of 0.8‰ and
measured stability from variability in roll and yaw rates using a
handlebar-mounted inertial measurement unit (IMU). Results showed that
roll stability in particular was impaired by alcohol intoxication.
Furthermore, individuals differed in their awareness of performance
degradation. In a test-track study, \citet{Andersson2024} intoxicated cyclists
up to a target BAC of 1.0‰ and measured instability with an IMU-equipped
bicycle. Both yaw rate and roll rate were suggested as suitable
performance indicators.

While these studies shed light on how alcohol may degrade bicycle-riding
stability, detailed knowledge on the effect of alcohol on e-scooter
riding is scarce. \citet{Zube2022} conducted a test-track experiment on an
outdoor test course with e-scooter riders, gradually intoxicated up to a
BAC of 1.40 g/kg, kept track of riding errors on the course, and
conducted medical tests focusing on balance performance. The results
indicated that BACs as low as 0.21 g/kg led to a decrease in riding
performance. Furthermore, lower balancing scores correlated with
impaired riding performance, suggesting that balance tests may be
suitable complementary field sobriety tests for e-scooter riders. A
follow-up study found a slight acute tolerance (``Mellanby effect'') in
riding performance \citep{Zube2023} as performance in the alcohol
intoxication ascending limb was 92\% of the performance in the
descending limb. These results were most evident when riding on a narrow
track. A review on DUI by \citet{Holland2017} found a Mellanby effect was
generally present for subjective measures---drivers felt less
intoxicated and more willing to drive on the descending limb of the BAC
curve---while objective performance was worse.

While previous studies have successfully shown the impairment potential
of alcohol on e-scooter riding, detailed and measured data and knowledge
on rider behavior and e-scooter kinematics have been largely absent.
However, this information is crucial to support data-driven
decision-making. The aim of this study was to support such data-driven
prevention of e-scooter crashes caused by alcohol intoxication and
provide deep insights into its effects on rider behavior. Our
contribution is twofold: 1) we present a multi-modal dataset (which we intend to share)
including kinematic and gaze measurements, collected in a controlled
alcohol-intoxication experiment using a novel e-scooter riding
simulator, and 2) we present a first analysis of the effects of alcohol
on e-scooter riding from the collected sensor data and rider
characteristics along the perception\emph{-}action chain.

\section{Method}\label{method}

\begin{figure}[htbp]
\centering
\includegraphics[width=6.26654in,height=1.63779in]{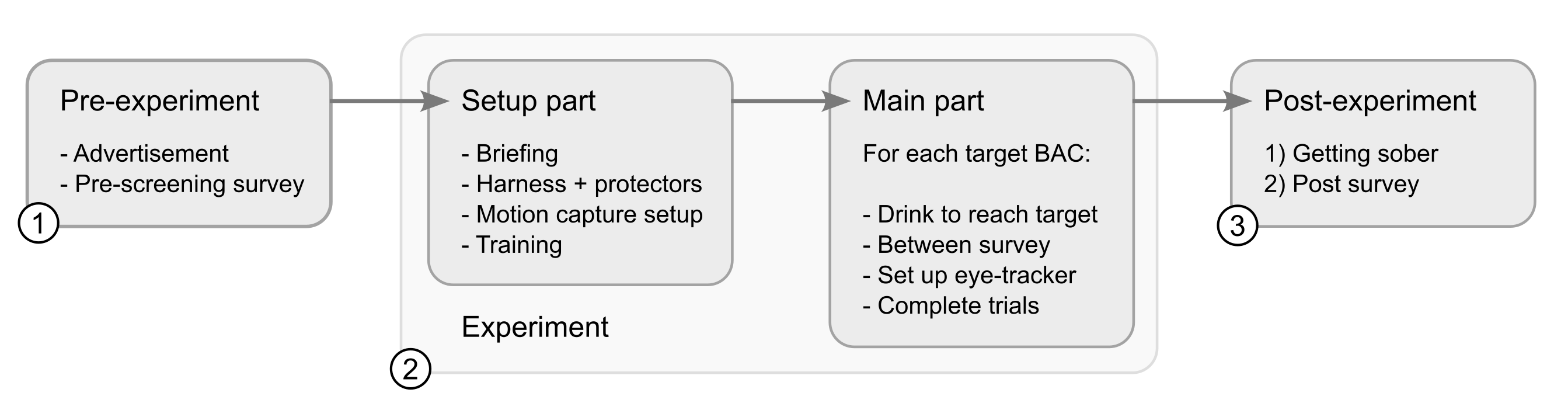}
\caption{The main phases that participants went through: 1) pre-experiment
recruitment, 2) the experiment itself, and 3) post-experiment stages.
BAC = Blood Alcohol Concentration.}
\label{fig:exp-phases}
\end{figure}

We conducted a controlled experiment with participants in a novel
micromobility simulator to study the effects of alcohol on rider
behavior throughout the complete \emph{perception}-\emph{action} chain.
The study consisted of three phases: 1) pre-experiment preparations
including advertisement and participant screening, 2) the experiment
itself, and 3) a post-experiment survey (Fig.~\ref{fig:exp-phases}). The study was approved by the Swedish Ethical Review Authority
(ref. 2025-02893-01 with amendment 2025-04833-02).

\subsection{Participants}\label{participants}

Participants were recruited via public advertising and word of mouth.
The inclusion criteria were: 1) ability to ride a bicycle, 2)
\textgreater20 years of age, 3) alcohol-experienced social drinkers (≥2
alcohol units/months for the previous 6 months), and 4) being able to
communicate in English. Exclusion criteria were: 1) pregnancy (known or
suspected), 2) breastfeeding, 3) \textgreater14/21 (female/male) alcohol
units (12-14 g) per week, 4) AUDIT (Alcohol Use Disorders Identification
Test) score \textgreater{} 14, 5) ongoing somatic or psychiatric
illness, 6) ongoing drug therapy that may interact with alcohol or
affect the liver, 7) any pathological injury that limits mobility, and
8) previous involvement in a serious traffic accident.

Potential participants were pre-screened for eligibility and to help
balance gender distribution. After signed informed consent and fulfilled
inclusion/exclusion criteria, study specific information was collected,
including previous experience riding an e-scooter (including while
intoxicated). Twenty-one participants were consecutively scheduled for
the experiment on a first-come, first-served basis. Out of these, one
did not feel comfortable enough in the simulator setup during the
training and was therefore not able to proceed to the actual experiment.
For another participant, we did not run the simulation environment
correctly and therefore excluded the data from the analyses since the
visual stimuli differed from those given to the other participants. We
gave participants two cinema tickets as a reward.

\subsection{Experimental Setup}\label{experimental-setup}

\begin{figure}[htbp]
    \centering
    \includegraphics[width=1.0\linewidth]{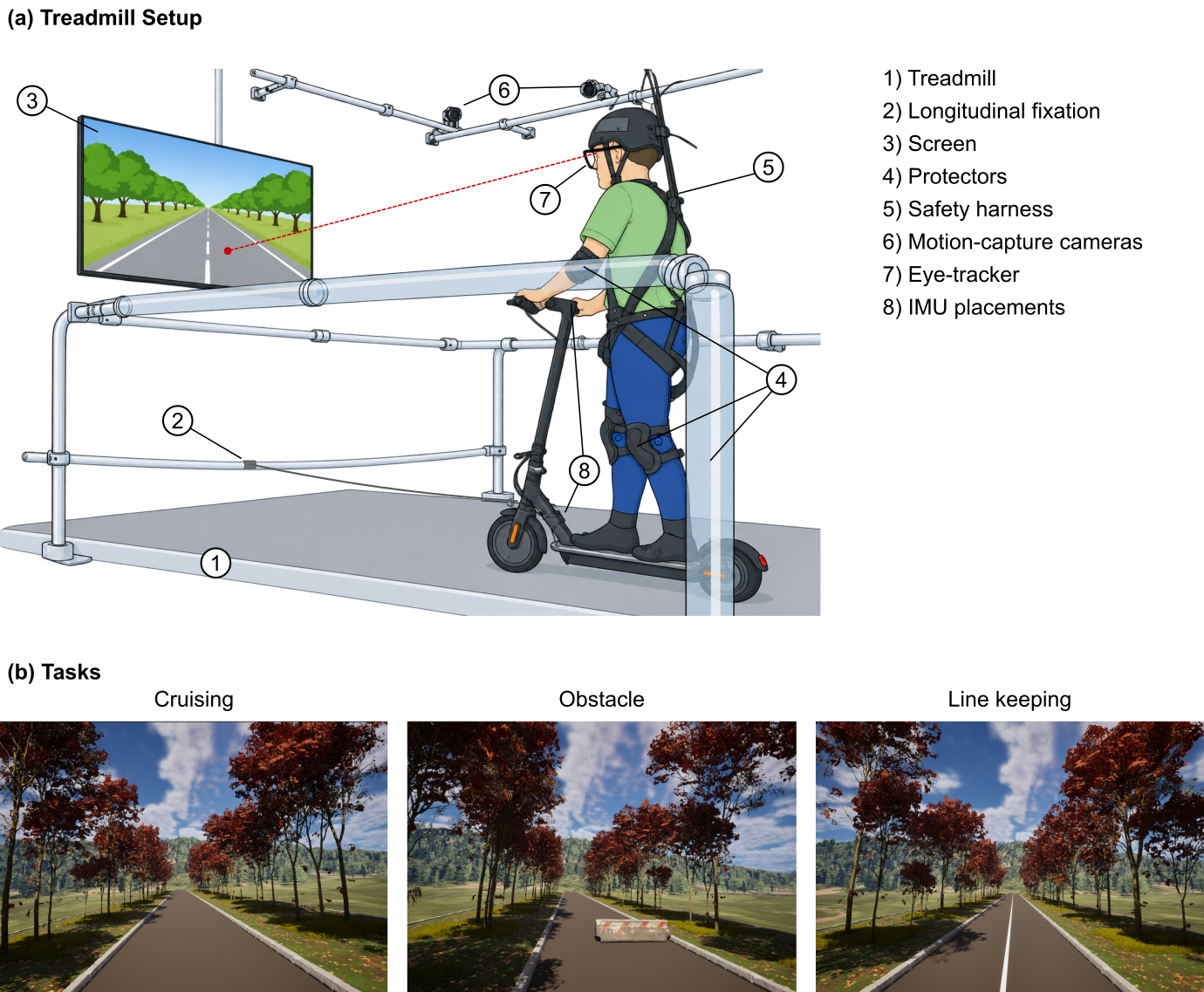}
    \caption{Panel a:
Micromobility simulator at Chalmers FUSE. The simulator consists of a
treadmill (1), on which the e-scooter is fixed in the longitudinal
direction with an elastic cord, but can move laterally with a sliding
mechanism (2). The participant riding the e-scooter obtains visual
information on a screen (3), which is connected to the motion-capture
system (6). The participant wears knee and elbow protectors and the
rails are padded (4). The participant is further secured with a harness
that triggers an emergency stop of the treadmill in case of a fall (5).
The motion-capture system consists of 12 cameras that are installed
around the treadmill to capture the whole volume of possible marker
positions (6). An eye-tracker registers participants' gaze behavior (7),
and two IMUs are installed on the vehicle: one on the handlebar and one
on the frame (8). A video of the simulator in action can be found at
\url{https://youtu.be/FyWcg4nSh38}. Panel b: Screenshots of the three
tasks participants were presented with in the Unreal Engine simulation.}
    \label{fig:exp-setup}
\end{figure}

The experiment took place in the micromobility simulator in the
Physiology Lab at Chalmers FUSE, equipped with a 3.5 × 2.5 m treadmill
(Rodby RL3500E), on which participants rode a small e-scooter (E-Wheels
E2S V2). The simulator setup was adopted from \citep{Dozza2026}. The
e-scooter was fixed in the longitudinal direction by an elastic cord,
which was attached to a horizontal bar with a sliding bearing that
allowed lateral movement of the e-scooter. Brakes and throttle of the
e-scooter were disabled for safety. The lab was equipped with a Qualisys
motion capture (MoCap) system, linked to a 3D visualization shown to
participants in real time on a screen (Fig.~\ref{fig:exp-setup}). The synchronization between participants' movements and the
visualization on the screen was achieved through the Qualisys live link,
which streamed MoCap data to a 3D visualization created in Unreal Engine
by \citet{Dozza2026}. This setup allowed participants to ride on the
treadmill while, at the same time, moving inside a virtual world, which
improved the realism of the experiment and allowed us to conduct
different riding tasks in a repeatable manner.

The MoCap system comprised 12 Miqus MoCap cameras recording marker data
at a sampling rate of 300 Hz (SD of calibration deviation was generally
below 0.5 mm), via Qualisys Track Manager (QTM; version 2025.2). We
placed markers on the vehicle, the participant, and the screen, mainly
to track the motion of the riders and the vehicle. All markers were
reflective spherical markers with varying diameter between 8 and 20 mm.
The e-scooter had a total of 17 markers to track its steer (4 markers),
frame (6 markers), and front wheel (7 markers), all defined as rigid
bodies in QTM. To track participants' body movements, we used the 41
suggested marker positions from the Qualisys Sports Marker Set, based on
the anatomical landmark definitions from \citet{vansintjan_2007}. Three head
markers were placed on top of the helmet to track its position, which
served mainly as an input to the Unreal Engine visualization to update
the first-person viewpoint in real time. The lateral position of the
rider was updated with the marker positions of the e-scooter frame. Four
markers on the corners of the screen were added as a reference for
eye-tracking.

To further capture information about the motion of the vehicle, we
attached two inertial measurement units (IMUs) to the e-scooter: one on
the handlebar to measure steering behavior, and one on the platform to
measure swaying/rolling behavior. Rental e-scooters contain such
sensors; therefore, it was of interest to understand to what extent we
could measure intoxicated riding based on IMU readings alone, and to
provide these data for predictive modeling efforts. We used Muse IMUs
from 221e, which recorded data from a 3D accelerometer and gyroscope at
200 Hz.

We also recorded participants' gaze behavior with an eye-tracker. We
used the Tobii Pro Glasses 3, which record gaze origin and direction, as
well as pupil diameter at 50 Hz. To record data, we used the
Qualisys-Tobii interface: data from the eye-tracker were streamed via
Wi-Fi to the computer running QTM and automatically stored with the
MoCap data. We further attached the Tobii marker clusters to the frame
of the glasses, which allowed QTM to estimate 3D gaze origin and
direction in the MoCap coordinate system.

To keep track of participants' blood alcohol concentration (BAC), we
measured breath alcohol concentration (BrAC) as a proxy, with a
hand-held breathalyzer (Dräger A6000 Nordic). The device is equivalent
in accuracy to the one used by \citet{Andersson2023} and the Swedish police.
For the range of target BACs we tested, its accuracy is reported as the
maximum of 0.0017\% BAC and 1.7\% of the measured BrAC value.

As a safety measure, participants had to wear a harness connected to an
emergency shutdown of the treadmill, which was triggered if a
participant started falling, to prevent a fall onto the treadmill's
surface. In addition, one of the experimenters was always watching the
participant and was ready to push an extra emergency stop button
whenever needed. Participants were required to wear a helmet, as well as
knee and elbow protectors. We also had sickness bags in place, in case a
participant felt ill or nauseous. A medical doctor involved in the
project was always available for consultation.

\subsection{Experimental Procedure}\label{experimental-procedure}

The experiment was broadly structured into three phases: 1) setup, 2)
experiment, and 3) post-experiment questionnaire (Fig.~\ref{fig:exp-phases}).

\emph{Setup Part}

Participants were briefed on experimental procedure, the collected data,
and the safety mechanisms in place and included after written informed
consent. Additionally, participants signed a discharge form, in which
they indicated a trusted person who would come and pick them up after
the experiment. Prior to alcohol administration, participants then
performed a baseline breath test to confirm sobriety and familiarize
themselves with the device.

Next, participants were prepared for the MoCap recording; loose clothing
were fixed and reflective elements covered, to facilitate the placement
and visibility of the markers. We then attached 38 of the 41 markers to
the participant with double-sided tape, while the three head markers
were already attached to the helmet. Using a static recording of the
participant with all markers, we created an AIM (automatic
identification of markers) model in QTM.

All participants started with a training session to reduce the learning
effect and to practice riding the e-scooter on the treadmill. The
training session consisted of a ride without simulation at speeds
gradually increasing from low (6 km/h) to high (20 km/h). Once
comfortable, participants practiced each trial of the experimental
protocol with the visualization.

\emph{Experimental Protocol}
The protocol involved six different \emph{trials}, mostly adapted from
\citet{Dozza2026}, resulting from variations of 1) riding \emph{task}, and
2) treadmill \emph{speed} (Table~\ref{tab:exp-conditions}). Three
tasks were designed to test participants' riding performance: 1)
Cruising, 2) Obstacle avoidance, and 3) Line keeping. All tasks were
simulated on a straight road surrounded by trees for enhanced speed
perception (Fig.~\ref{fig:exp-setup}b). Participants were
instructed to ride as they usually would, imagining they were taking an
e-scooter home from a party.

In the cruising task, participants were given no further instructions;
this task had no obstacles and served as a baseline
(Fig.~\ref{fig:exp-setup}b, left panel). The cruising task was
always the first trial of a round, carried out at 20 km/h, and the last
trial, carried out at decreasing speed (from 6 to 2 km/h in 0.5 km/h
steps). In the obstacle-avoidance task, participants had to avoid
obstacles in the form of virtual road barriers, which appeared in
left-right alternating positions (Fig.~\ref{fig:exp-setup}b,
center panel). The appearance timings of obstacles were randomized
during the run (between 6 and 12 m at 6 km/h, and between 14 and 21 m at
20 km/h) but with the same random seed across participants and
intoxication levels (for consistency and to allow direct comparisons).
In the line-keeping task, participants were asked to stay as close as
possible to a straight white line on the ground
(Fig.~\ref{fig:exp-setup}b, right panel). Both the
obstacle-avoidance and line-keeping tasks were carried out at 6 and 20
km/h---two distinct representative speeds for e-scooter riders: In
Sweden (and many other countries), e-scooters are restricted to a 20
km/h maximum design speed \citep{transportstyrelsen2026}, and speed-limited to 6 km/h in
certain geofenced areas, e.g. with high pedestrian density
\citep{goteborg_overenskommelse_elsparkcyklar}. We randomized the order across participants and
intoxication levels. Only the obstacle-avoidance and line-keeping trials
were randomized across participants and intoxication levels.

\begin{table}[htbp]
  \centering
  \caption{The six trials that were completed by participants at each intoxication level.
  Only trials 1 and 6 were kept fixed each time (first and last trial),
  while the obstacle and line-keeping trials (trials 2--5, highlighted in
  bold) were randomized across participants and intoxication levels.}
  \label{tab:exp-conditions}
  \begin{tabular}{@{} l l c @{}}
    \toprule
    Trial & Task & Speed (km/h) \\
    \midrule
    1 & Cruising & 20 \\
    \textbf{2} & \textbf{Obstacle avoidance} & \textbf{6} \\
    \textbf{3} & \textbf{Obstacle avoidance} & \textbf{20} \\
    \textbf{4} & \textbf{Line keeping} & \textbf{6} \\
    \textbf{5} & \textbf{Line keeping} & \textbf{20} \\
    6 & Cruising & 6--2 \\
    \bottomrule
  \end{tabular}
\end{table}

\emph{Main Part}

The main part of the experiment was carried out for 1) a sober baseline
(target BAC of 0.0‰), 2) intermediately intoxicated (target BAC of
0.5‰), and 3) highly intoxicated (target BAC of 0.8‰). For the
intoxicated rounds, the amount of alcohol for each participant to
consume for target BAC was calculated using the Widmark formula,
combined with the Seidl factor to take participants' height and weight
into account \citep{Seidl2000}. For the second intoxicated round,
participants' BrAC was used to calculate additional alcohol
administration needed to reach target BAC level (0.8‰). Participants
could choose from a limited number of hard liquors (vodka, whisky, and
rum, containing 35--40 vol\% alcohol) and were instructed to drink as
fast as they could comfortably manage, to reach the target BACs in a
timely yet safe manner. Participants further had to stick to the same
alcoholic drink for both rounds, as done by \citet{Zube2022}. After
participants had finished their drink, we waited 15 minutes to absorb
the alcohol and to accommodate the requirements of the breathalyzer
manufacturer for reliable BrAC measurements.

Before each treadmill round/level, participants completed questions on
subjective intoxication and perceived riding performance (inspired by
\citet{Andersson2023}; see Supplementary Material for the full questionnaire).
In this paper, we focused on three questions: 1) ``Do you feel drunk?''
(scale from 1 = ``not at all'' to 7 = ``very much/extremely''), 2)
``Would you ride an e-scooter in real traffic if you wanted to?'' (1 =
``no problems'' to 5 = ``unable to ride''), and 3) ``How would you rate
your current e-scooter riding performance?'' (1 = ``no problems'' to 5 =
``unable to ride''). We then equipped participants with the eye-tracker
and performed a manual calibration to allow synchronization with the
MoCap data (since data were streamed to the Qualisys computer via
Wi-Fi): participants were asked to keep looking at a target marker while
slowly rotating their head left/right and up/down. The offset of the
eye-tracker data was estimated in post-processing as the offset that
resulted in the strongest signal correlation between the MoCap head yaw
angle and the eye-tracker gaze yaw angle signal.

\emph{Debriefing}

After completed experiment, subjects were allowed to leave the
facilities with their designated companion after documented decreasing
BrAC. After completed experiment, participants received a
post-experiment questionnaire to capture their riding experience in the
different trials and at the different intoxication levels, as well as
their risk-propensity baseline via the Sensation Seeking Scale
questionnaire (SSS-V), as done by \citet{Andersers2024} and \citet{Andersson2024}.

\subsection{Data Processing}\label{data-processing}

\emph{Trajectory Data}

To characterize the effects of alcohol on riders' path deviations, we
used the lateral position of the center of the e-scooter frame, as done
by \citet{Dozza2026}. For the line-keeping task, we computed the SD of
lateral position (SDLP), a metric that is common in
driving-under-the-influence research and expresses the amount of
deviation from the ideal path following the line \citep{louwerens1987relationship, Verster2011}.
For the obstacle-avoidance task, we computed the SD of lateral
clearances (SDLC) between the rider (lateral position of the frame) and
the closest edge of the obstacles during a trial. This metric expresses
the rider's consistency in avoiding obstacles during the trial. We did
not consider the width of the rider for simplicity and because the
absolute values of lateral clearance cannot be validated (obstacles were
only shown on a screen). Instead, we were interested in relative
differences across intoxication levels.

\emph{Vehicle Kinematics}

To quantify the effects of alcohol on vehicle kinematics, we calculated
the SD of the e-scooter steer rate and roll rate. Both steer and roll
rate are essential components of riders' balancing behavior
\citep{Kovacsova2016}, and were shown by \citet{Andersson2024} to be impacted by
alcohol for bicycle riding. We measured steer and roll rate from the
IMUs on the handlebar and frame, respectively. Both IMUs were
synchronized to the MoCap/eye-tracker data via maximum-correlation
analysis between angular rates around similar axes (vertical axis of
steer and frame). In line with \citet{Andersson2024}, we used SD to express
variability in the angular rates as a proxy for instability. We lost
part of the data from the frame-mounted IMU for two participants; we
replaced these with the SDs from the estimated MoCap 6DOF rigid body
roll rate. A Pearson correlation analysis between SD roll rate from IMU
and MoCap resulted in r = 0.999, suggesting a good-enough agreement for
the analyses in this paper.

\emph{Gaze Data}

To process the synchronized gaze data, we adopted the I-VT attention
filter from Tobii \citep{olsen2012tobii}. First, we calculated the average (3D)
gaze origin and direction of the left and right eyes. Next, we linearly
interpolated short gaps of length up to five samples (=50 ms). We then
applied a median filter with a window length of five samples to smooth
the signals. From the gaze direction, we calculated the angular gaze
velocity as a measure of riders' path-scanning speed. We then applied
the IV-T filter to the gaze velocity to detect fixations, using the
default velocity threshold of 30 deg/s and a minimum fixation duration
of 60 ms. To quantify possible effects on path-scanning behavior, we
calculated the saccade rate and mean saccade velocity per trial, key
gaze metrics that previous research on driving under the influence has
shown to be affected by alcohol \citep{Ahlstrom2025}.

\begin{figure}[htbp]
\centering
\includegraphics[width=6.26806in,height=1.68417in]{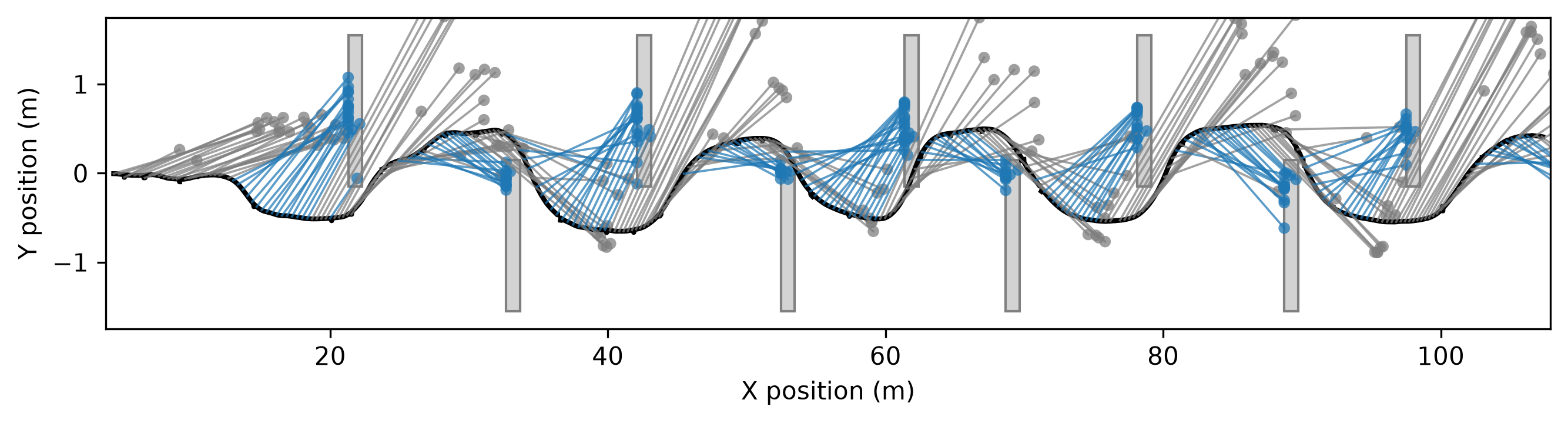}
\caption{Detection of gaze targets for an example obstacle-avoidance trial at 6
km/h, down-sampled to 5 Hz for visualization purposes. Blue dots are
glances hitting an obstacle, gray dots are glances hitting the ground.
The origin of each line marks the head/helmet position.}
\label{fig:gaze-targets}
\end{figure}

We further computed task-specific metrics. For the line-keeping task, we
quantified the variability of the lateral position of the ground contact
of the rider's gaze as a measure of impairment. This rests on the
assumption that a non-impaired rider fully focuses on the line with
little variability. An increase in the SD of the lateral gaze location
may therefore indicate difficulty in focusing. To detect when the rider
was looking at an obstacle vs. the ground, we re-projected the 3D gaze,
measured with the help of the MoCap system, back into the Unreal Engine
coordinates (Fig.~\ref{fig:gaze-targets}). We then calculated the
location in 3D space where the gaze vector hit either the ground or an
obstacle and summarized the ratio of the number of glances on obstacles
vs. ground.

\subsection{Statistical Analysis}\label{statistical-analysis}

We focused our descriptive analyses on the line-keeping and
obstacle-avoidance tasks because these most clearly represent two
distinct aspects of e-scooter riding inherently linked to safety: 1)
precise path tracking and balancing, and 2) steering and avoiding
collisions. The results include the data from 19 participants; for gaze,
data from 16 participants were available.

To understand and quantify the combined effect of different parameters
on the different metrics under the influence of alcohol, we developed a
set of Bayesian statistical models. We fitted a model for each of the
eight metrics: four task-independent metrics (SD steer rate, SD roll
rate, saccade rate, mean saccade velocity) and four task-specific
metrics (line-keeping task: SD lateral position, SD gaze lateral
position; obstacle-avoidance task: SD lateral clearance, proportion of
glances on obstacles). All models were fitted with the Python package
bambi (v. 0.18.0; \citep{Capretto2022}), using four Markov chain Monte Carlo
(MCMC) chains with 1000 warm-up draws each and 1000 actual draws used
for inference. We inspected MCMC convergence with the default metrics
(Rhat) and qualitatively verified a reasonable fit for each metric
(known as ``posterior predictive checks''; included in the Supplementary
Material). We generally summarized model parameter posterior
distributions with 89\% credible intervals (CIs) and highlighted
``clear'' effects whenever the CI excluded zero.

The model formulas were set up to include an interaction between
intoxication level (categorical: L0, L1, L2) and the other fixed
effects: task (categorical: line-keeping vs. obstacle), speed
(categorical: 6 km/h vs. 20 km/h), gender (categorical: male vs.
female), age (continuous), experience riding an e-scooter (continuous),
and the total SSS-V score (continuous). All continuous variables were
standardized (centered on their mean and then divided by their SD) to
allow comparisons between them.

For task-independent metrics, we used the following formula (\(L\) =
level, \(T\) = task, \(V\) = treadmill speed, \(G\) = gender, \(A\) =
age, \(E\) = e-scooter experience, \(S\) = SSS total score, \(ID\) =
participant ID; superscript \(s\) denotes standardized):

\begin{equation}
\begin{aligned}
    &\text{Metric}_i \sim \text{Distribution}(\mu_i) \\[6pt]
    &\begin{aligned}
        \mu_i = \beta_0 &+ \beta_L L_i + \beta_T T_i + \beta_V V_i + \beta_{TV} T_i V_i + \beta_G G_i + \beta_A A_i^s + \beta_E E_i^s + \beta_Q S_i^s \\
        &+ L_i\bigl( \beta_{LT} T_i + \beta_{LV} V_i + \beta_{LTV} T_i V_i + \beta_{LG} G_i + \beta_{LA} A_i^s + \beta_{LE} E_i^s + \beta_{LQ} S_i^s \bigr) \\
        &+ u_{\text{ID}[i]}
    \end{aligned} \\[6pt]
    &u_{\text{ID}[i]} \sim \mathcal{N}(0, \sigma_{\text{ID}})
\end{aligned}
\end{equation}

$\text{Distribution}$ denotes the likelihood distribution chosen per metric,
with its characteristic parameter modeled denoted by \(\mu\). For all
continuous metrics, we first log-transformed the metric before
standardization and chose a Gaussian distribution; for the proportion of
glances on obstacles, bounded between 0 and 1, we chose a Beta
distribution and kept the metric's original proportion scale. The
task-specific metrics were modeled on the data of a specific task;
therefore, the task variable was omitted from the formula.

To better understand how well different modalities may help predict
intoxicated riding, we further fitted exploratory Bernoulli (logistic
regression) models to distinguish between the sober (L0) and intoxicated
(L2, 0.8‰ target) level. We tested different variations of predictors,
including riding context (task and speed), the kinematics metrics (SD
steer rate, SD roll rate), glance metrics (saccade rate, mean saccade
velocity), and the riding-task-dependent path-deviation metrics (SDLP
for the line-keeping task, SDLC for the obstacle-avoidance task). The
models were fitted on the data---now from all three tasks---from the 16
participants with complete multi-modal data. We evaluated and compared
the different model variants using leave-one-participant-out
cross-validation, with accuracy, area under the receiver-operating
characteristic curve (AUC), sensitivity (L2), and specificity (L0). We
chose a classification threshold of 0.5 for calculating these metrics.
For computational reasons, we fitted each model with two MCMC chains
with each 1000 samples.

\section{Results}\label{results}

\subsection{Intoxication---Measured and
Perceived}\label{intoxicationmeasured-and-perceived}

\begin{figure}[htbp]
\centering
\includegraphics[width=0.66\linewidth]{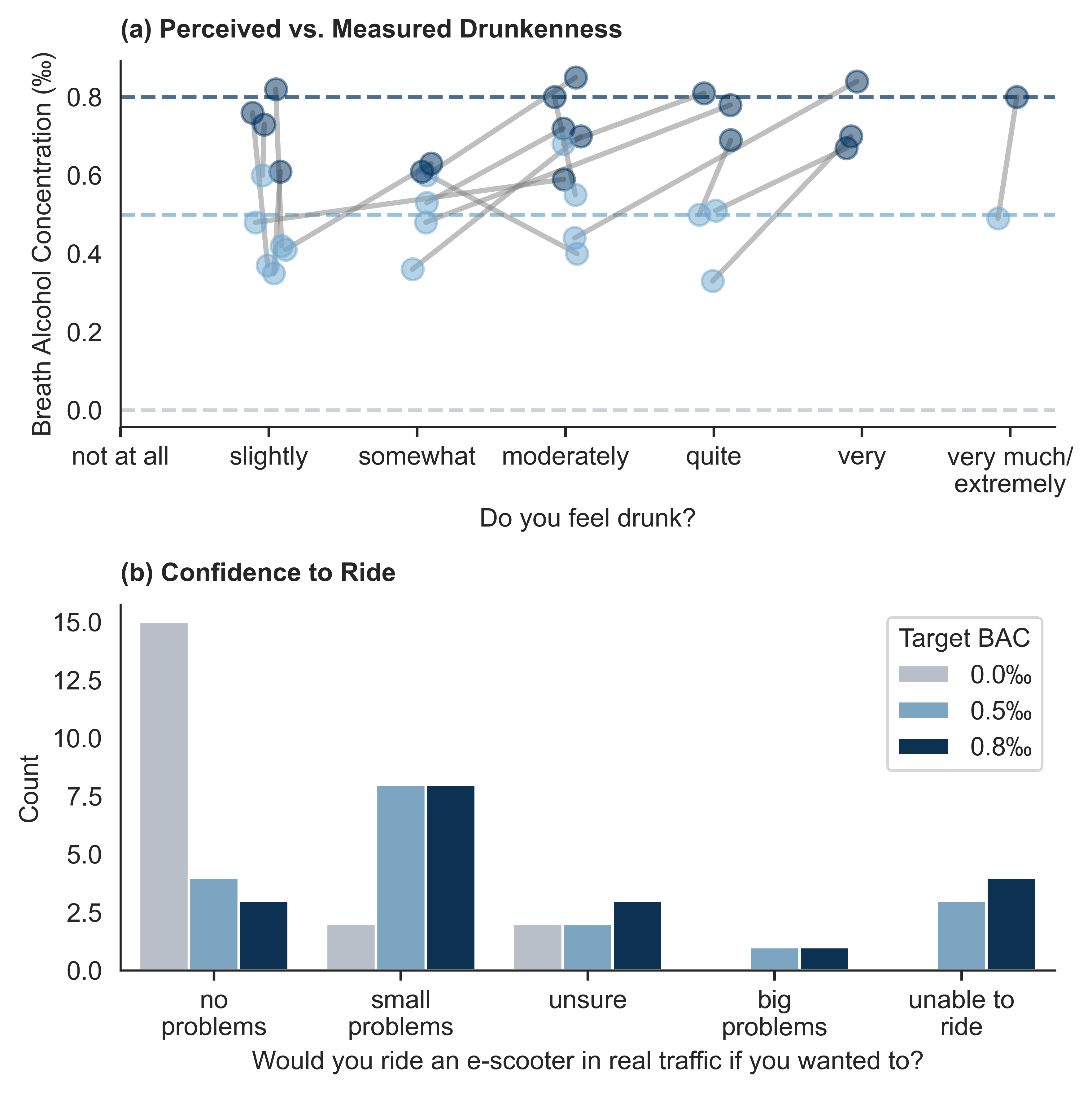}
\caption{Breath
alcohol concentration vs. subjective feeling of drunkenness for 18
participants at different target blood alcohol concentration (BAC; panel
a). Each line represents one participant. One participant is excluded
here since the survey response at L1 was missing. Panel b: Perceived
willingness to ride an e-scooter in real traffic at different
intoxication levels. (L0 = sober, L1 = 0.5‰ BAC target, L2 = 0.8‰ BAC
target.)}
\label{fig:brac}
\end{figure}

We analyzed data from 19 participants (5 females), who were, on average,
29 (standard deviation, SD = 7) years old, weighed 74.4 (SD = 12.9) kg,
were 177.1 (SD = 8.3) cm tall, and had an AUDIT score of 4.4 (SD = 1.8).
Participants reached the target BACs with varying accuracy. For the
first target (0.5‰), we measured a mean BrAC of 0.47‰ (SD = 0.09‰). For
the second target (0.8‰), participants reached a mean BrAC of 0.72‰ (SD
= 0.08‰), i.e., slightly under target. Participants' self-reported
feeling of drunkenness (answer to the question ``Do you feel drunk?'')
generally seemed to correlate with their BrAC measurements, while
absolute perception varied greatly between individuals
(Fig.~\ref{fig:brac}). Four individuals reported only
slight feelings of drunkenness for both intoxication levels, and one
indicated extreme feelings of drunkenness at both levels. One
participant's reported feeling of drunkenness even decreased at the
second level. Participants generally indicated more problems in their
confidence to ride an e-scooter in real traffic with increasing
intoxication level (with four indicating an inability to ride), while
three individuals indicated no problems even at the highest level
(Fig.~\ref{fig:brac}).

\subsection{Behavioral Impairment Along the Perception-Action
Chain}\label{behavioral-impairment-along-the-perception-action-chain}

\emph{Path Deviations}\label{path-deviations}

\begin{figure}[htbp]
\centering
\includegraphics[width=1.0\linewidth]{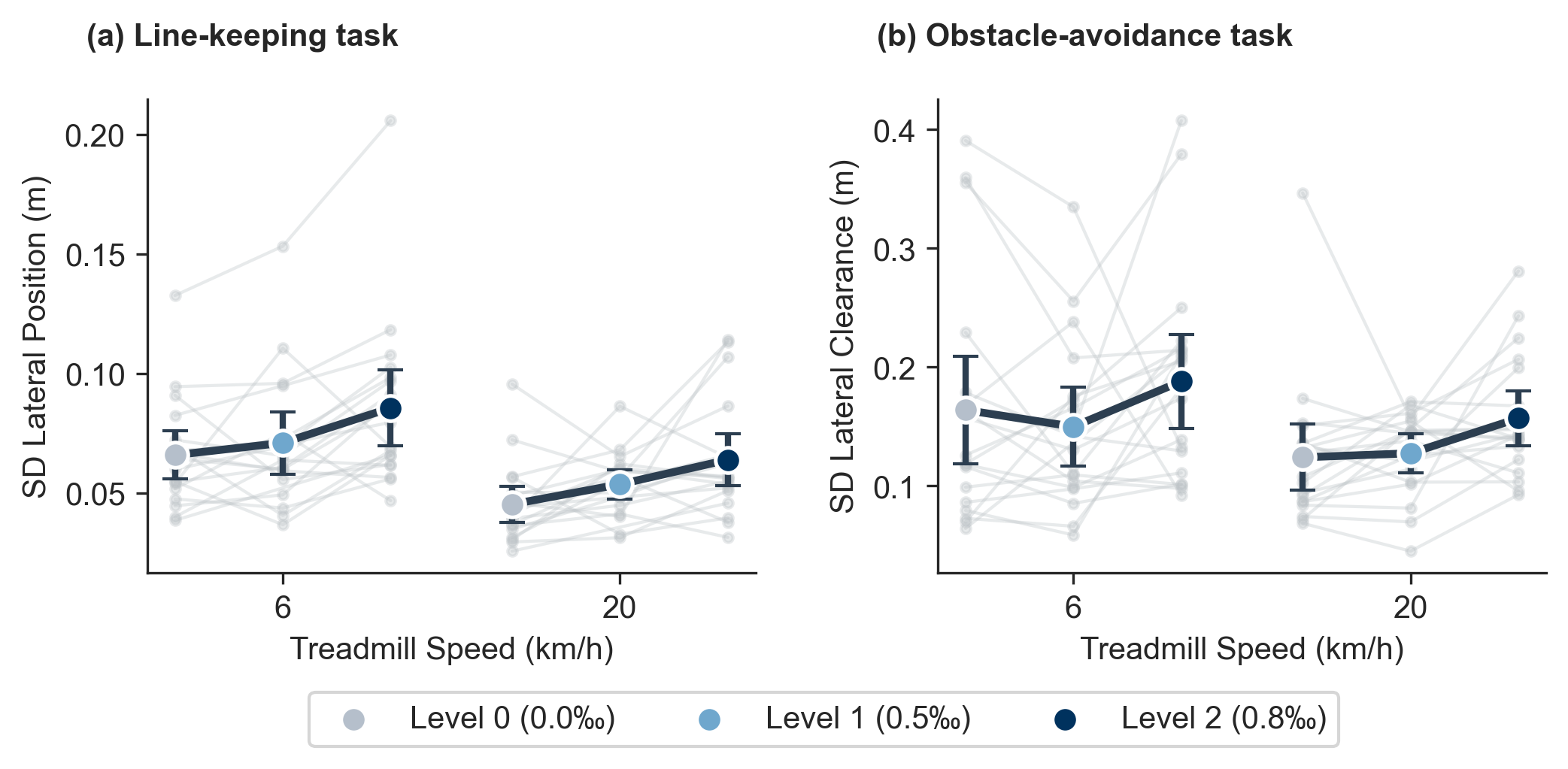}
\caption{Standard deviation (SD) of lateral position in the line-keeping task
(panel a), and lateral clearance of obstacles in the obstacle-avoidance
task (panel b), at different intoxication levels and treadmill speeds.
The blue dots are the mean, the error bars the 95\% confidence
intervals. Grey dots and lines represent individual participants.}
\label{fig:results-path}
\end{figure}

\begin{figure}[htbp]
\centering
\includegraphics[width=1.0\linewidth]{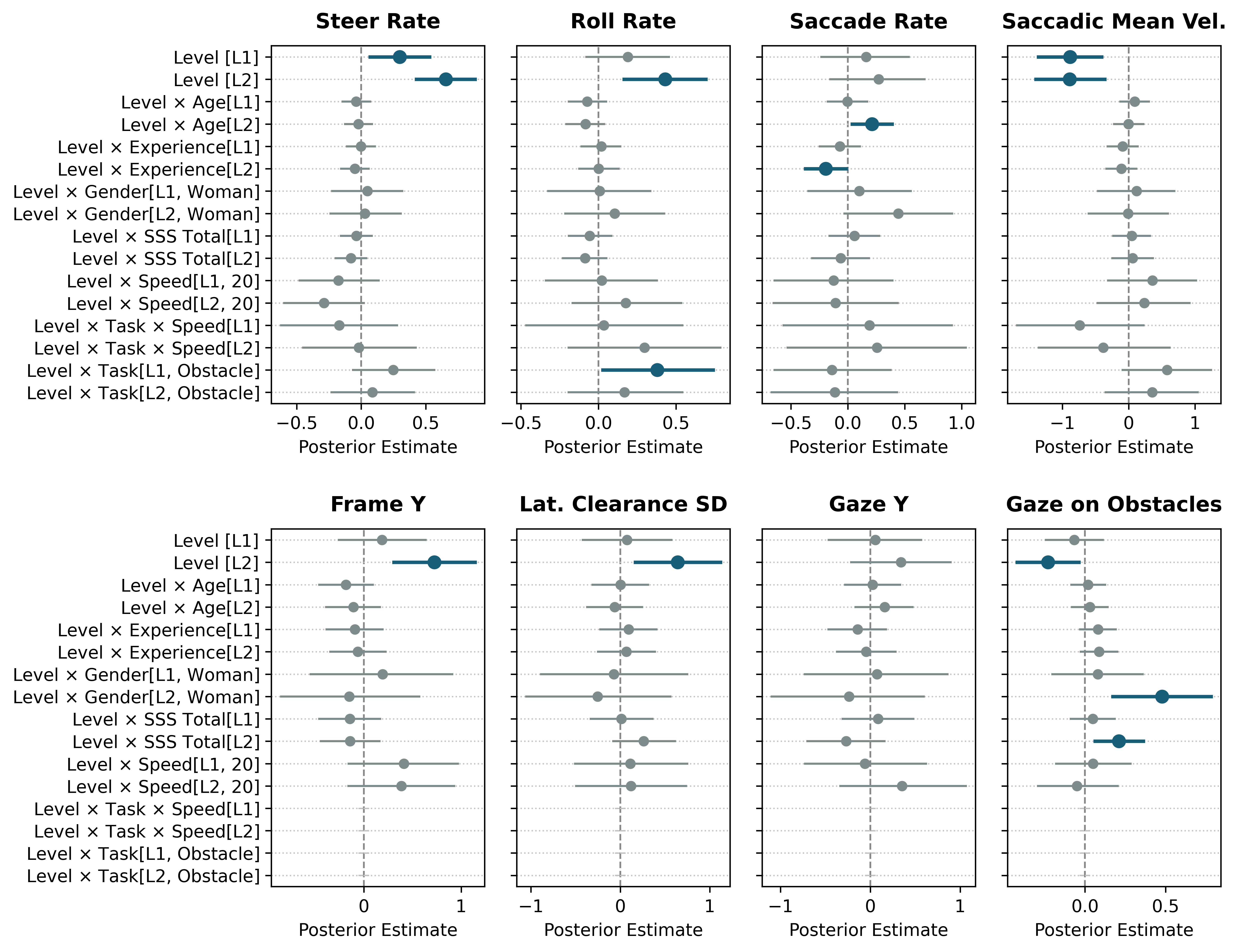}
\caption{Bayesian model
posterior estimates of fixed-effects parameters. The upper panels show
generic metrics and the lower panels the task-specific metrics
(Line-keeping: Frame Y, Gaze Y; Obstacle: Lat. Clearance SD, Gaze on
Obstacles). The baseline is a male, riding sober, line-keeping task, at
6 km/h. Only the interactions with intoxication level are shown here (L1
= 0.5‰ BAC target, L2 = 0.8‰ target). The dot represents the mean and
the horizontal bar the 89\% credible interval (CI) of the posterior
distribution of a parameter. A parameter whose complete 89\% CI excludes
zero is highlighted in blue. ``Experience'' denotes the experience in
riding an e-scooter (from low to high), ``SSS\_Total'' denotes the total
score of the Sensation Seeking Scale (SSS-V) questionnaire. All
estimates are on a standardized scale. The complete summary of
parameters can be found in the Supplementary Material.}
\label{fig:model-forest}
\end{figure}

We observed progressive degradation in riding trajectories with
increasing intoxication levels. In the line-keeping task, riders' SDLP
generally increased for both speeds (Fig.~\ref{fig:results-path}a). While this degradation was more consistent at the higher target
(0.8‰), behavior varied more among riders at the first target (0.5‰)
with some riders even showing lower SDLPs at that level. The statistical
model confirmed the increase in SDLP at the highest intoxication level
(Fig.~\ref{fig:model-forest}). Differences between individuals
existed at both speeds: while roughly 40\% of riders consistently
worsened in SDLP with intoxication level, around 20--35\% stabilized
SDLP at the 0.5‰ target, and one rider even improved consistently across
all levels.

In the obstacle-avoidance task, performance in SDLC similarly degraded
with increasing intoxication levels at both speeds
(Fig.~\ref{fig:results-path}b), revealing that riders became less
consistent in obstacle-avoidance performance. Average SDLC increased
with intoxication level; however, variability among individuals remained
high. While most riders experienced a drop in consistency at the 0.8‰
level (confirmed by the Bayesian model; Fig.~\ref{fig:model-forest}), many (about 40--60\%) improved at the 0.5‰ level. As seen in
line-keeping, one rider (not the same) consistently improved across all
levels. While we noticed distinct changes in consistency, overall,
participants' average paths appeared notably similar across intoxication
levels (see Fig.~\ref{fig:trajectories-low} and
Fig.~\ref{fig:trajectories-high} in the Appendix).

\emph{Steer and Roll Kinematics}\label{steer-and-roll-kinematics}

\begin{figure}[htbp]
\centering
\includegraphics[width=1.0\linewidth]{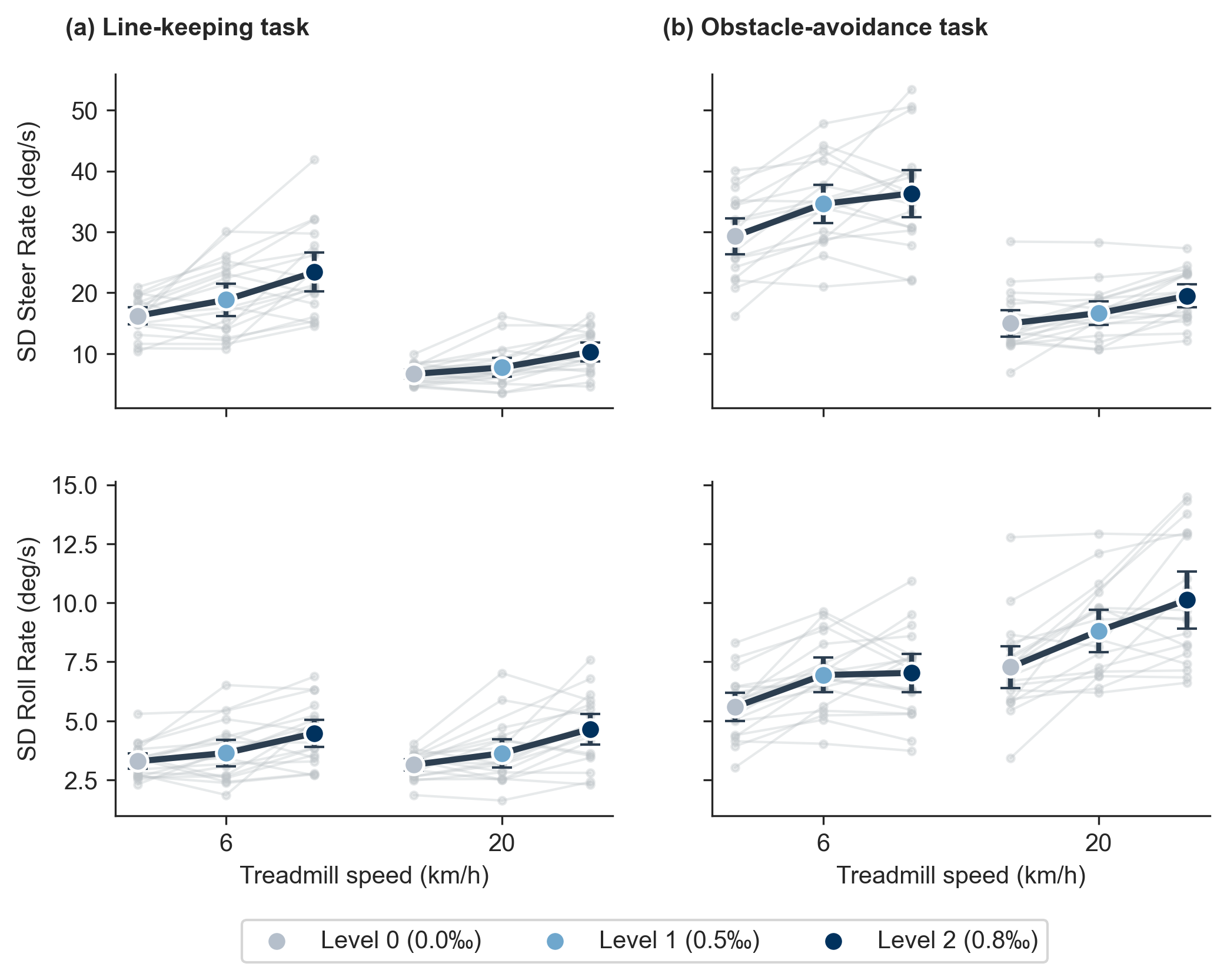}
\caption{Effects
of alcohol intoxication on steer rate and roll rate across tasks
(columns) and speeds (groups). The blue dots are the mean, the error
bars the 95\% confidence intervals. Grey dots and lines represent
individual participants.}
\label{fig:results-dynamics}
\end{figure}

Effects of alcohol intoxication were also clearly visible in rider
control, with riders exhibiting greater instability in both steer and
roll behavior of the e-scooter as intoxication increased. Specifically,
in the line-keeping task, instability, measured through variability (SD)
in both steer rate and roll rate, increased with increasing intoxication
level across both speeds (Fig.~\ref{fig:results-dynamics}). The
increase was generally more pronounced in the low-speed trials and
variability in SD increased with intoxication level. The statistical
model confirmed the SD-increasing effect of intoxication at both levels,
irrespective of task (Fig.~\ref{fig:model-forest}).

Roll kinematics appeared similarly affected. Variability in roll rate
generally increased with intoxication (Fig.~\ref{fig:results-dynamics}); however, only the change from sober to the 0.8‰ target resulted in
a clear increase in roll rate SD according to the statistical model. For
the 0.5‰ target, we found a potential task-specific interaction effect:
In the obstacle-avoidance task, participants exhibited greater roll
instability than during line-keeping (Fig.~\ref{fig:model-forest}).

We did not find any gender- or age-specific effects in our analysis;
however, we again found differences between individuals. While 37-42\%
of participants consistently increased in variability during the
line-keeping task, a smaller subset of participants (11-37\%, depending
on task and metric) decreased SD at the intermediate 0.5‰ target,
indicating improved stability. Up to two riders (depending on task and
metric) consistently stabilized in steer and roll kinematics across
intoxication levels.

\emph{Gaze Behavior}\label{gaze-behavior}

\begin{figure}[htbp]
\centering
\includegraphics[width=1.0\linewidth]{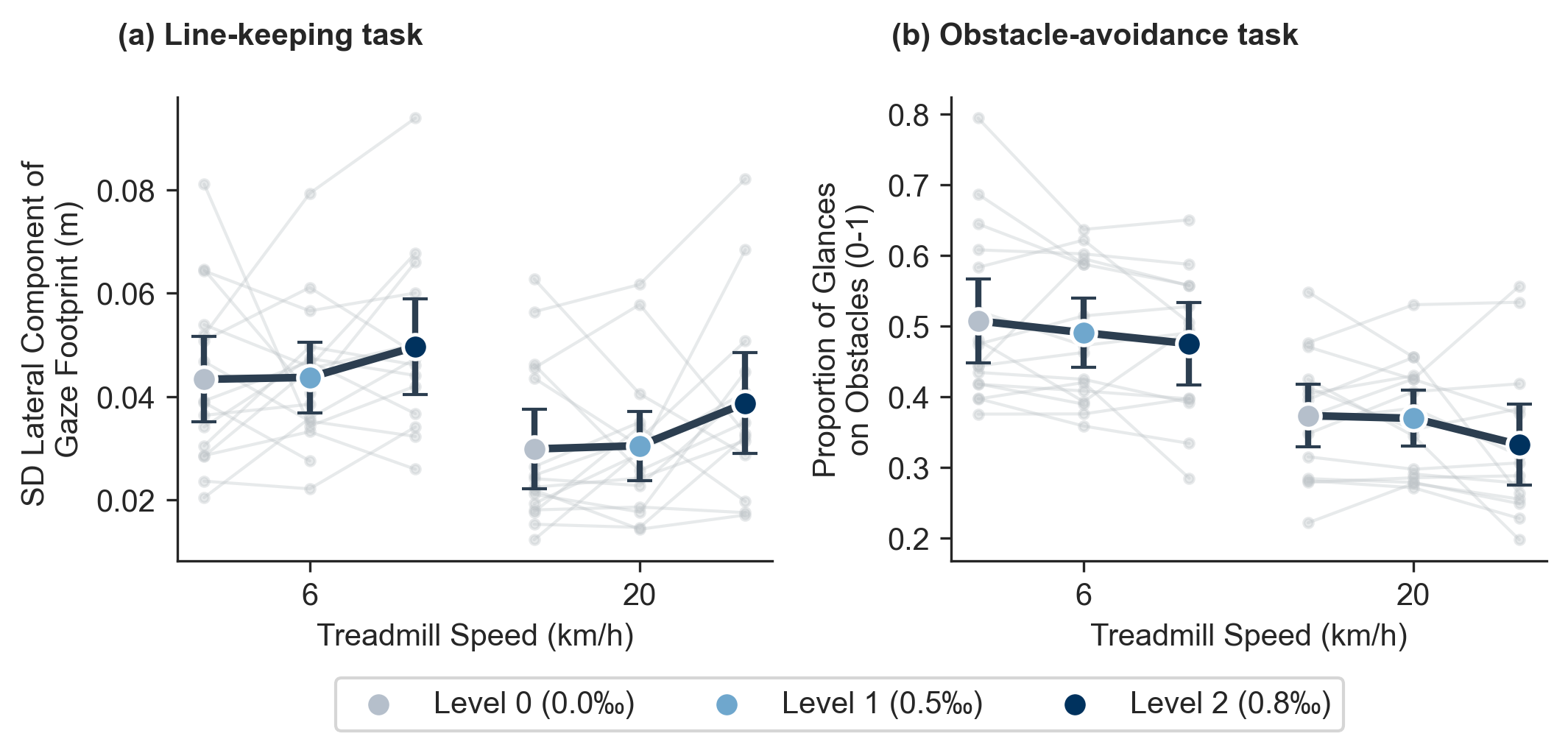}
\caption{Riding-task-specific gaze metrics: Standard deviation of the lateral
component of the gaze ground-contact point during the line-keeping task
(panel a), and the proportion of glances on obstacles during the
obstacle-avoidance task (panel b).}
\label{fig:results-gaze-specific}
\end{figure}

During the line-keeping task, participants' lateral gaze appeared to be
less stable with increasing intoxication level---particularly at the
0.8‰ target (Fig.~\ref{fig:results-gaze-specific}a); however, we did not
see this trend fully confirmed by the Bayesian model
(Fig.~\ref{fig:model-forest}). On the other hand, for the
obstacle-avoidance task, we found a trend toward decreasing proportions
of glances on obstacles with increasing intoxication
(Fig.~\ref{fig:results-gaze-specific}b). While this finding is also
reflected in the statistical model parameters for the 0.8‰ target,
females and individuals with higher sensation-seeking scores exhibited
greater proportions of glances on obstacles
(Fig.~\ref{fig:model-forest}).

\begin{figure}[htbp]
\centering
\includegraphics[width=1.0\linewidth]{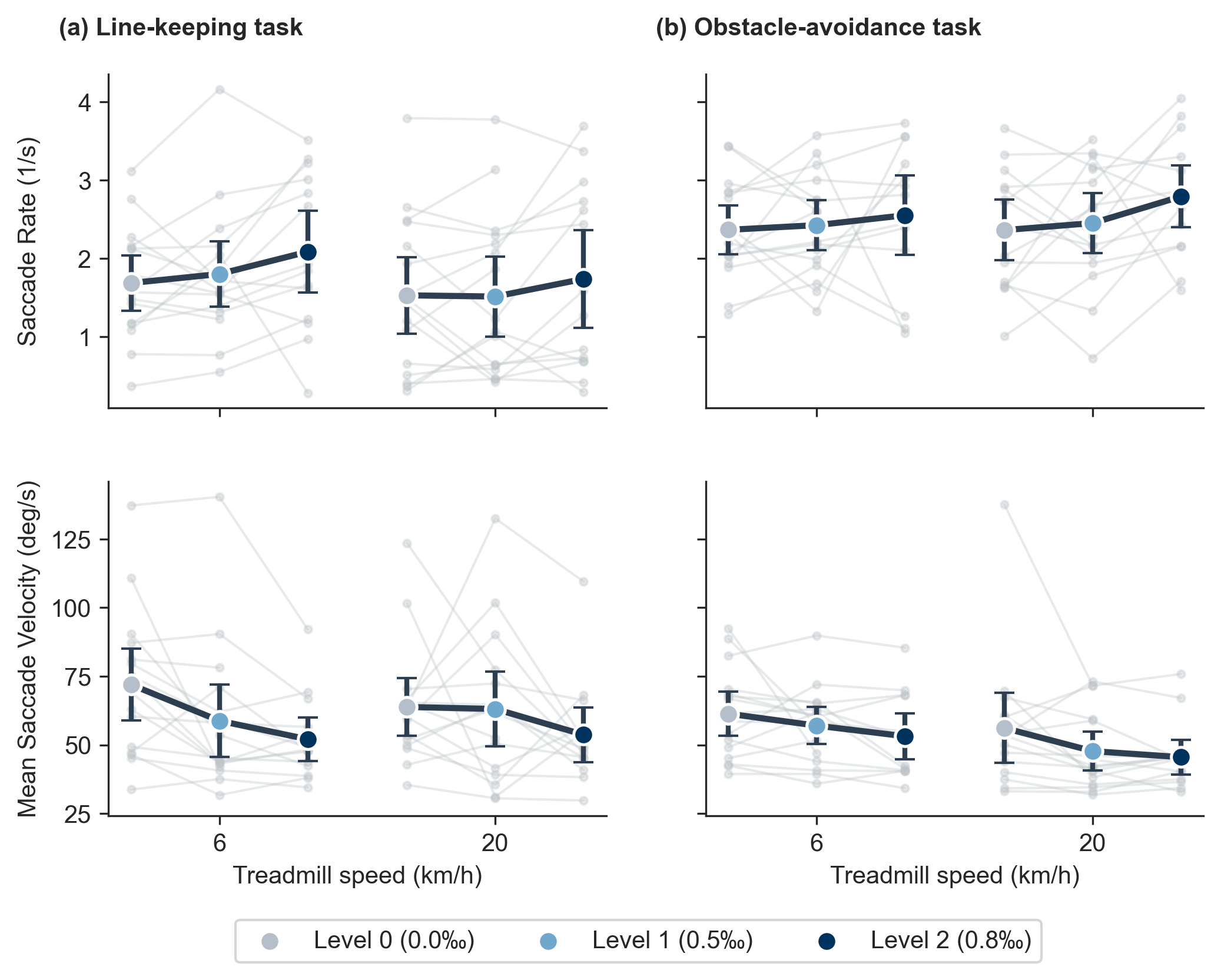}
\caption{Selected generic gaze metrics: saccade rate (panel a), and mean saccade
velocity (panel b).}
\label{fig:results-gaze}
\end{figure}

The effect of alcohol on gaze behavior was also visible from
non-task-specific metrics, notably the saccade rate and mean saccade
velocity. While saccades became more frequent under increased
intoxication (Fig.~\ref{fig:results-gaze}a), their velocity
decreased (Fig.~\ref{fig:results-gaze}b). The statistical models
confirmed this trend for mean saccade velocity (clear decrease at both
levels); however, the effects on saccade rate may be more complex. For
example, the models suggest there may be an interaction between age and
intoxication level, as well as between gender and level, where at the
0.8‰ target, older participants and females had more frequent saccades.
More experienced e-scooter riders further appeared to exhibit fewer
saccades at the 0.8‰ target (Fig.~\ref{fig:model-forest}).

\subsection{Cross-Domain Differences Between
Individuals}\label{cross-domain-differences-between-individuals}

\begin{figure}[htbp]
\centering
\includegraphics[width=1.0\linewidth]{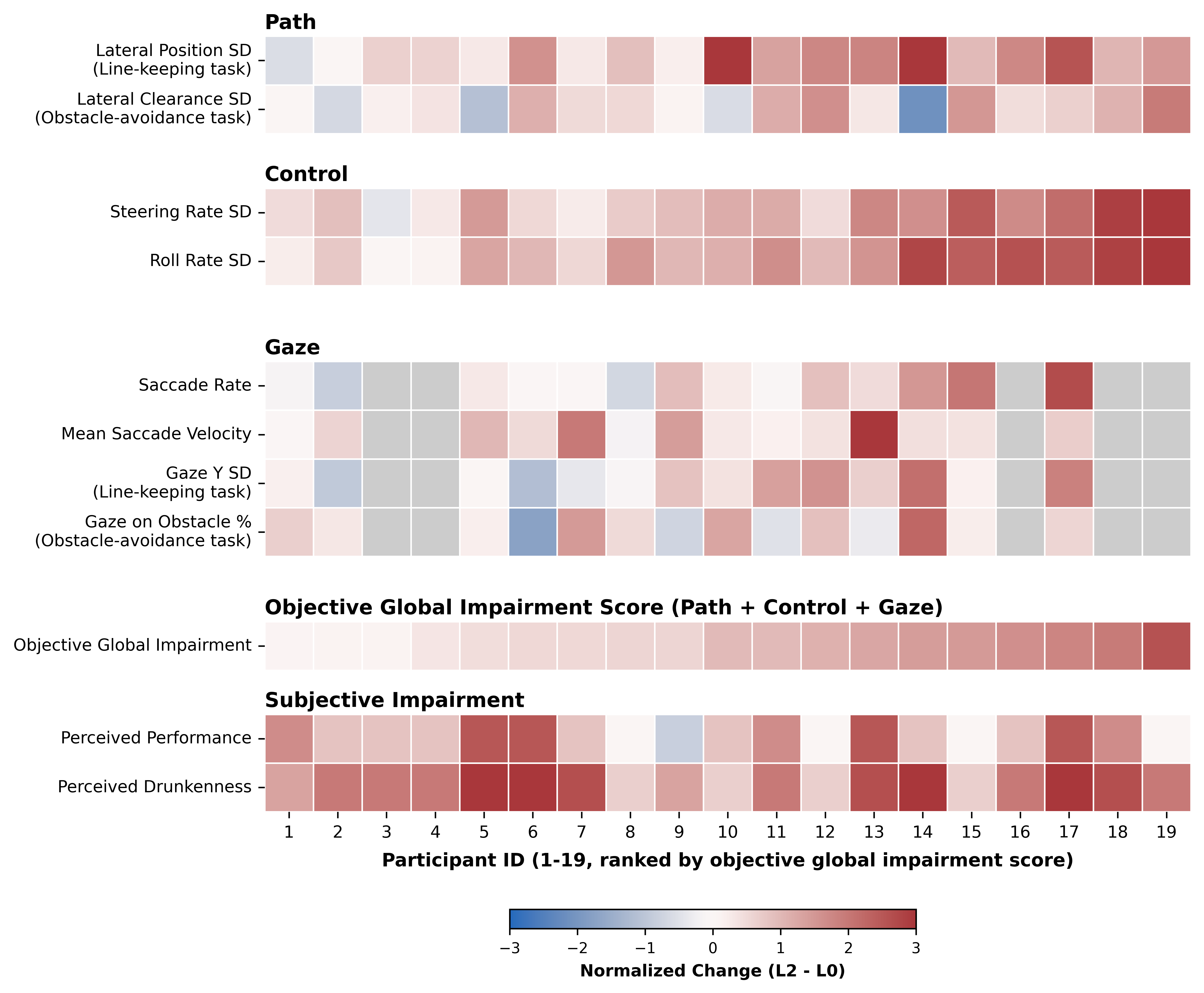}
\caption{Overview of alcohol-induced changes in riding behavior for all
individual participants across domain/modality (path, control, gaze),
and subjective perceived behavior. Each cell shows the difference of a
specific metric (row) between highest intoxication level (0.8‰) and
sober baseline, for a given participant (columns). Participants are
sorted by a global impairment score, which is the average of all average
(objective) impairment scores per domain. The differences are normalized
by the standard deviation of all participants. Grey cells indicate
missing data. Perceived impairment is shown under the ``Subjective''
category.}
\label{fig:individuals}
\end{figure}

To assess the heterogeneity of intoxication-induced degradation, we
sorted participants from least to most affected, according to an overall
``global'' impairment score, calculated simply as the grand mean of the
normalized changes in the metrics between the highest level and sober.
While global impairment across participants appeared surprisingly linear
and dominated by impaired control-related metrics
(Fig.~\ref{fig:individuals}), there may be different behavioral
phenotypes among intoxicated e-scooter riders. For example, riders on
the left side of the diagram were more resilient to alcohol yet appeared
to be aware of its effects due to sharper reported changes in perceived
drunkenness and performance. Other participants, located more in the
middle of the spectrum, showed selective degradation, across domains and
tasks. For example, ID=6 appeared more impaired in the path/control
domain while less or oppositely affected in gaze behavior. Some riders
showed increased instability in the line-keeping task, however, more
consistent behavior when avoiding obstacles (e.g., ID=10 and ID=14).

Perceived performance did not always match actual performance. For
instance, some participants indicated no/small problems in e-scooter
riding performance at the higher level while exhibiting
larger-than-sober variability in lateral clearance to obstacles (ID=15,
19; Fig.~\ref{fig:individuals}). Similarly, in the line-keeping
task, we observed individuals with larger-than-sober variability in
lateral position at the higher intoxication level while indicating only
small problems (ID=12). On the other hand, some participants who
indicated greater problems up to inability to ride could also be found
toward the objectively less-impaired, left end of the spectrum (ID=5,
6).

\subsection{Exploratory Intoxication
Classification}\label{exploratory-intoxication-classification}

The leave-one-participant-out cross-validation, based on the data with
all three tasks from 16 participants with complete data, further
highlighted the multi-modal variety in how intoxication affected riding
behavior. Combining different modalities generally resulted in an
increased accuracy (Table~\ref{tab:model-intox}). Similarly,
adding context-dependent metrics to the model generally improved its
performance; however, adding sensor info alone resulted in better
accuracies than context by itself (see, for instance, the increase in
accuracy between the context-only and glance-only model). The model with
task/speed context, kinematics, glance and path metrics performed best
overall in terms of accuracy (0.705), with a second highest AUC of
0.734, a sensitivity for L2 detection of 0.639, and an L0 specificity of
0.763 (Table~\ref{tab:model-intox}). However, the addition of
path-related metrics to the model only marginally improved accuracy
(from 0.699 to 0.705), while AUC dropped (from 0.746 to 0.734).

\begin{table}[htbp]
  \centering
  \caption{Intoxication-prediction performance of different model variants, evaluated with accuracy, ROC AUC, sensitivity of detecting drunk (L2 level), and specificity of detecting sober (L0 level). The best-performing model per metric is highlighted in \protect\colorbox[HTML]{A9D08E}{green}, the second best in \protect\colorbox[HTML]{E2EFDA}{light green}, and the third best in \protect\colorbox[HTML]{FFF2CC}{yellow}.}
  \label{tab:model-intox}
  \resizebox{\textwidth}{!}{%
  \begin{tabular}{lcccc}
    \toprule
    \textbf{Model} & \textbf{Accuracy} & \textbf{AUC} & \textbf{Sensitivity (L2)} & \textbf{Specificity (L0)} \\
    \midrule
    Task/speed context only (Baseline) & 0.523 & 0.455 & 0.012 & \cellcolor{best}\textbf{0.978} \\
    Kinematics only & 0.608 & 0.643 & 0.494 & 0.710 \\
    Glance only & 0.625 & 0.646 & 0.566 & 0.677 \\
    Kinematics + Glance & 0.631 & 0.676 & \cellcolor{thirdbest}0.602 & 0.656 \\
    Task/speed + Kinematics & \cellcolor{thirdbest}0.670 & \cellcolor{thirdbest}0.713 & 0.530 & \cellcolor{secondbest}0.796 \\
    Task/speed + Glance & \cellcolor{thirdbest}0.670 & 0.653 & \cellcolor{best}\textbf{0.663} & 0.677 \\
    Task/speed + Kinematics + Glance & \cellcolor{secondbest}0.699 & \cellcolor{best}\textbf{0.746} & \cellcolor{secondbest}0.639 & 0.753 \\
    Task/speed + Kinematics + Glance + Path (Full Model) & \cellcolor{best}\textbf{0.705} & \cellcolor{secondbest}0.734 & \cellcolor{secondbest}0.639 & \cellcolor{thirdbest}0.763 \\
    \bottomrule
  \end{tabular}%
  }
\end{table}

\section{Discussion}\label{discussion}

\subsection{Alcohol Impairs Riders' Lateral Control and Glance
Behavior---but Individual Differences
Exist}\label{alcohol-impairs-riders-lateral-control-and-glance-behaviorbut-individual-differences-exist}

We found systematic effects of alcohol intoxication on riders' lateral
behavior throughout the entire perception-action chain. While the
effects were not as clear at the 0.5‰ level, at 0.8‰, most riders showed
signs that can be interpreted as impairment. In particular, riders'
saccade dynamics worsened: saccades became slower and, in part, more
frequent. This effect has been previously reported in the
driving-under-the-influence (DUI) literature \citep{Ahlstrom2025}.
Furthermore, we found that riders glanced less at obstacles in
obstacle-avoidance maneuvers and found a tendency toward greater glance
instability in the line-keeping tasks. This suggests that riders may
have difficulty focusing on specific environmental details required to
perform the riding task. These results align with established evidence
that alcohol impairs wakefulness, motor control, environmental
vigilance, visual function, and eye-movement behavior, all of which may
affect driving performance \citep{Liu2020, Pearson1999, Plawecki2018, MISSING_Silva2017}.

Riders further struggled with balancing the e-scooter, possibly caused
or amplified by the gaze impairment: key stability measures indicated an
increase in steer and roll variability with increasing intoxication.
\citet{Modig2013} reported similar effects on balancing. The measured
difficulty in balancing the e-scooter overall matched with participants'
indications: When feeling most intoxicated, the majority of the 17
respondents found the staying close to the line hardest (64.7\%),
followed by the obstacle-avoidance task (29.4\%), and the cruising task
(17.6\%; note that respondents could choose multiple tasks). Effects
were generally amplified at low speed, where balancing becomes more
challenging. These results are similar to what \citet{Andersson2023} reported
for intoxicated riding of bicycles. However, given that e-scooters
require more balancing than bicycles because the rider stands upright,
and the e-scooter is a more unstable vehicle because of its smaller
wheels, it can be hypothesized that the effects of alcohol on e-scooter
riding are even stronger. Future studies could investigate this
comparison to decide, for example, if bicycles and e-scooters should be
subject to the same regulations for intoxicated riding.

Riders' impairment was also observable from riders' path control,
possibly as a consequence of the kinematic instability: paths deviated,
in part clearly, when riding at 0.8‰. Riders showed worse performance in
following a straight line and were more inconsistent in avoiding
obstacles. These results are in line with \citet{Zube2022} and suggest
that intoxicated riders may have a higher risk of falling or colliding
with obstacles such as pedestrians or infrastructure on real roads. We
assume that these effects are stronger on real roads that require more
attention to the environment compared to our simplified lab setup. These
findings suggest that SDLP, a common performance metric to detect
driving under the influence, may also apply to e-scooter riding under
the influence \citep{Zube2022}.

While we observed general patterns across riders, our results point to
inter-individual differences in both directions (some were more
affected, some less), which may be in line with the results for cyclists
from \citet{Hartung2015}. Some individuals even performed better at
intermediate intoxication levels, but then worse at 0.8‰. This suggests
that alcohol may increase riding fluency at intermediate levels, at
least in simple riding tasks. This could perhaps be one explanation,
alongside impaired decision making, for some subjects reporting no
difficulties. It could also influence the willingness to ride in
real-life situations reported by some subjects even at high intoxication
levels, while objectively impaired riding ability, indicating a risk of
riders overestimating their capabilities when riding intoxicated
\citep{Andersers2024, Andersson2023}. On the other hand, some participants showed more
awareness of their intoxication level. These results indicate a more
complex process for risk taking and performance in riding an e-scooter
under the influence of alcohol, including distinct behavioral phenotypes
among intoxicated riders, prior alcohol experience, alcohol tolerance,
age and gender. Our results further suggest that impairment detection
benefits from involving multiple sensor domains; this is emphasized by
the fact that certain riders may be less affected in specific domains,
i.e., suffer from selective impairment.

BAC is a clear marker of alcohol intake but is influenced by several
factors such as BMI, alcohol consumption level, and food intake. Hence,
BAC level is an indicator of drunk driving/riding in the legal eye, but
the effect on driving performance could be more complex. Alcohol
tolerance, as well as inter-individual differences in pharmacological
effects of ethanol may influence performance. In some cases, performance
could seemingly be improved at low levels of BAC, possibly due to
reduced nervousness and relaxed muscles initially produced by alcohol,
but also due to acute tolerance (Mellanby effect) affecting subjective
intoxication and willingness to drive \citep{Holland2017}. However, not only
performance but also cognitive impairments influence risk, and are
evident even after a single dose of alcohol \citep{Comley2020, GARRISSON2021106052}.

Taken together, our results suggest that neither BrAC nor the subjective
feeling of drunkenness is, in isolation, a reliable indicator of how
well an individual can ride. Although participants were brought to
similar BrAC levels (SD below 0.1‰ at both targets), the resulting
changes in riding behavior differed widely: at the 0.5‰ target, a
considerable share of riders performed as well as or better than when
sober, and even at the 0.8‰ target, a few riders showed little
measurable degradation. Self-assessment was no more informative: the
feeling of drunkenness reported at the same level ranged from slight to
extreme, and some riders who reported no or only small problems showed
clearly larger-than-sober variability in their riding. In contrast,
impairment left measurable traces in what riders actually did, i.e., in
vehicle kinematics, gaze behavior, and path deviations, and a simple
classifier based on these measures distinguished sober riding from
riding at the 0.8‰ target for unseen participants with an accuracy of
0.705. This suggests that countermeasures could target the observable
signs of impaired riding rather than relying only on an alcohol
concentration or on riders' own judgment. Two caveats apply: our design
had only three intoxication levels and was not intended to quantify the
relationship between BrAC and performance within a level, and, at the
group level, performance did degrade with increasing BrAC.
Behavior-based detection should therefore be seen as a complement to,
not a replacement for, legal limits.

\subsection{Practical Applications}\label{practical-applications}

Our results can support data-driven efforts to prevent intoxicated
e-scooter riding. For example, predictive intoxication detection models
that run in real time on e-scooters may use insights from this study to
select suitable features for classifying a rider as intoxicated. This
study was able to measure clear increases in steer and roll
variability/instability during intoxicated riding, measured by IMUs that
are similar to those installed in rental e-scooter fleets
\citep{Pai2025}. Features related to the variability in angular rates,
therefore, may be a promising indicator to detect intoxicated riding.

We further have some initial evidence that different sensor modalities
may be complementary. A combination of different modalities may yield
the best detection performance. While general signatures of intoxication
could be measured in e.g. saccade dynamics or steer/roll rate
variability, detection performance clearly improved with
context-dependent metrics (speed and riding task in our case). These
insights may further guide a more general detection of unsafe riding,
not necessarily due to intoxication. Future work should aim at
developing more sophisticated models to predict intoxicated riding. Such
models could exploit frequency-domain features in the time-series
signals, or test entropy-based measures that have been used in research
on driving under the influence \citep{MISSING_Kersloot2003}.

Moving from a simple BrAC limit enforcement to measuring actual riding
performance degradation may be a more accurate and objective method of
combating crashes due to intoxication, essentially allowing those who
may be less affected by the same BrAC value to continue their ride while
stopping those who have measurable issues with stability. Yet, it is
important to consider that a higher steer/roll stability may not
eliminate the risk of crashing: For example, riders may be more focused
on keeping balance but miss out on important details in their
environment, such as pedestrians or suddenly appearing vehicles. In
fact, our eye-tracking results indicate a tendency toward fewer glances
on obstacles and slower saccades; these trends indicate riskier riding
behavior, in which responses to sudden demands for attention may be
impaired under intoxication. Also, cognitive function, reaction time and
decision making are all impaired at even low levels of BAC
\citep{GARRISSON2021106052}.

Infrastructure-based traffic sensors could provide promising
complementary data that may be used to detect intoxicated riding by
quantifying spatial risk. As our results indicate, riders exhibit higher
spatial risks when riding under the influence of alcohol, such as
increased variability in lateral position when riding straight, or
decreased consistency in avoiding obstacles. Such deviations could be
measured by traffic sensors and inform municipalities about where and
when drunk riding happens and identify crash-risk ``hotspots'' to
resolve.

The dataset can enable future research and development efforts to combat
intoxicated e-scooter riding. The data can be used to train predictive
models, including real-time IMU-based classifiers for detecting
intoxicated riders. These efforts could compare the different IMU
positions that we used to decide which mounting position is better.
Additionally, our relatively high sampling rate of 200 Hz could enable a
deeper analysis of the sensitivity of the detection performance with
respect to sampling rate. The time-synchronized eye-tracking data may
provide an additional source of features for a classification algorithm
that may further improve accuracy. The MoCap data available from the
e-scooter may provide a source of data for assessing spatial deviation
to train classifiers that could run on infrastructure-based traffic
sensors. Finally, the data may also provide more general insight into
how riders control an e-scooter, for example, how they mount and
accelerate, gradually building up balance. Furthermore, the data could
be used to develop algorithms that can predict the orientation from IMU
measurements by using the MoCap orientation as the ground truth.

\subsection{Limitations and Future
Work}\label{limitations-and-future-work}

This study did not employ a sober control group---a measure commonly
used to isolate the effects of alcohol on behavior from other possible
confounding factors. In our within-subject design, the most obvious
confounder would be the learning effect that makes subjects perform
better over time because they gain practice with the riding task.
Including a placebo group in experimental alcohol studies is challenging
and was not feasible in the current study. To minimize learning effects
during the experiment, we ensured that participants were given enough
training in the beginning. Still, we cannot rule out a learning effect
which might have attenuated the behavioral impairment effect of alcohol
(i.e., the true effect of alcohol on riding may be worse than what we
measured). For example, the individuals who appeared to perform better
under alcohol might have actually experienced a stronger learning
effect. A learning effect might also explain the fewer glances on the
obstacles with increasing intoxication level as participants became more
familiar with the obstacles' positions/distances.

Another limitation of this study is the limited number of participants,
which may restrict the generalizability of the results. However, our
number of participants and overall results are in line with previous
studies; therefore, at least the direction of effects can be considered
credible. Participants further had rather low AUDIT scores because of
the ethical concern that drove our inclusion criteria; we therefore may
not be able to generalize to populations that are more used to drinking
alcohol (and may be at higher risk of crashing). Alcohol intoxication is
biphasic: due to the restricted experiment time, we could only
investigate the ascending limb of the BAC curve, however, the descending
limb may deserve even greater attention because, e.g., sleepiness may
contribute to the overall impairment \citep{Zube2023}. Also, the effect of
prior alcohol intake was not addressed in these analyses.

Our riding tasks were rather simple in nature---a result of the
technically challenging treadmill setup, the elevated risk of crashing
with increasing intoxication level, and the need for experimental
control. Future work should aim at adding elements of surprise to test
whether alcohol impairs riders' reaction time and performance in more
urgent collision-avoidance scenarios. This may reveal if riders who do
not show obvious signs of impairment in kinematics or trajectory are
indeed at lower risk of crashing. Furthermore, in this work, we focused
on riders' lateral control because the simulator setup did not allow
braking or accelerating. Future work should assess in detail how riders'
longitudinal control may be affected by alcohol, for example, with
test-track experiments \citep{Andersson2024, Zube2022}. Future work should also
conduct detailed studies of riders' body kinematics to better understand
the link between gaze behavior and vehicle kinematics. This could be
done with the help of the MoCap data from this study, which we aim to
publish in the future.

For the gaze analysis, it should be noted that the direct re-projection
of the gaze into the Unreal Engine simulation environment is not
perfect: The simulation environment was hand-tuned to appear as
realistic as possible to the rider. Projecting the gaze measured in the
lab coordinate system directly back into the simulation ignores possible
transformations in between. While absolute values of e.g.
gaze-on-obstacle ratios should therefore be interpreted with caution,
relative effects between intoxication levels should still hold since the
transformation was consistent across trials.

\section{Conclusions}\label{conclusions}

Alcohol intoxication impairs e-scooter riders' complete
perception-action behavior, resulting in impaired lateral kinematics and
inconsistencies in path following. Saccades became slower and glances on
key environmental details decreased. Both steer and roll rates increased
in variability, indicating increased difficulty in balancing the
vehicle. This impairment was most visible at the higher intoxication
level (0.8‰) in balancing-heavy tasks such as straight riding at low
speed. Some individuals deviated from these trends, showing opposite
effects, particularly at the intermediate 0.5‰ level. Therefore, BAC
level alone may not be the best measure of impaired riding. Adding
further variables such as observed riding performance may be a more
accurate method for intoxication detection and more effective to avoid
crashes and injuries. IMUs and traffic cameras may be suitable sensors
to detect intoxicated e-scooter riders and are already available on
e-scooters and in infrastructure. Ultimately, our results indicate that
combining different sensor modalities can yield better-performing
intoxication detection.

\section*{Acknowledgments}\label{acknowledgments}
We would like to thank the 21 participants who donated their valuable
time to take part in this study. We further thank Niyathi Kini for
supporting the data collection. We thank Henrik Hörlin, Peter Bäckgren
and Kristina Henricson Briggs for providing access and assistance around
the lab at Chalmers FUSE.

This work was carried out jointly within the projects: \emph{MicroTOX},
funded by Vinnova (Sweden's innovation agency), the Swedish Energy
Agency, and Formas (the Swedish Research Council for Sustainable
Development) through the DriveSweden program (ref. 2023-01047),
\emph{Stöd till MinTOX}, funded by the Swedish Transport Agency through
the Skyltfonden program (ref. 2024/106354), and \emph{MinTOX and
MicroSIM}, funded by the Area of Advance Transport at Chalmers.

Claude was used to find relevant literature and revise the text of this
paper. The final version of the paper has been checked by all authors
who take full responsibility for the scientific correctness of the text.



\bibliography{library}

@inproceedings{MISSING_Kersloot2003,
  author    = {Kersloot, T. and Flint, A. and Parkes, A.},
  title     = {Steering entropy as a measure of impairment},
  booktitle = {Young Researchers Seminar},
  publisher = {TRL Limited},
  year      = {2003}
}

@article{MISSING_Silva2017,
  author  = {Silva, J. B. S. and Cristino, E. D. and de Almeida, N. L. and de Medeiros, P. C. B. and dos Santos, N. A.},
  title   = {Effects of acute alcohol ingestion on eye movements and cognition: A double-blind, placebo-controlled study},
  journal = {PLOS ONE},
  volume  = {12},
  number  = {10},
  pages   = {e0186061},
  year    = {2017},
  doi     = {10.1371/journal.pone.0186061}
}

@article{Holland2017,
author = {Holland, Michael G. and Ferner, Robin E.},
doi = {10.1080/15563650.2017.1296576},
issn = {1556-3650},
journal = {Clinical Toxicology},
month = {jul},
number = {6},
pages = {545--556},
pmid = {28277803},
title = {{A systematic review of the evidence for acute tolerance to alcohol – the “Mellanby effect”}},
url = {https://www.tandfonline.com/doi/full/10.1080/15563650.2017.1296576},
volume = {55},
year = {2017}
}

@techreport{olsen2012tobii,
address = {Danderyd, Sweden},
author = {Olsen, Anneli},
institution = {Tobii Technology},
month = {mar},
title = {{The Tobii I-VT Fixation Filter: Algorithm Description}},
type = {White Paper},
year = {2012}
}

@article{GARRISSON2021106052,
author = {Garrisson, Harriet and Scholey, Andrew and Ogden, Edward and Benson, Sarah},
doi = {10.1016/j.aap.2021.106052},
issn = {00014575},
journal = {Accident Analysis \& Prevention},
month = {may},
pages = {106052},
title = {{The effects of alcohol intoxication on cognitive functions critical for driving: A systematic review}},
url = {https://www.sciencedirect.com/science/article/pii/S000145752100083X https://linkinghub.elsevier.com/retrieve/pii/S000145752100083X},
volume = {154},
year = {2021}
}

@article{Stray2022,
author = {Stray, August Vincent and Siverts, Henrik and Melhuus, Knut and Enger, Martine and Galteland, P{\aa}l and N{\ae}ss, Ingar and Helseth, Eirik and Ramm-Pettersen, Jon},
doi = {10.1001/jamanetworkopen.2022.26701},
issn = {2574-3805},
journal = {JAMA Network Open},
month = {aug},
number = {8},
pages = {e2226701},
pmid = {35969397},
title = {{Characteristics of Electric Scooter and Bicycle Injuries After Introduction of Electric Scooter Rentals in Oslo, Norway}},
url = {https://jamanetwork.com/journals/jamanetworkopen/fullarticle/2795144},
volume = {5},
year = {2022}
}

@article{louwerens1987relationship,
author = {Louwerens, J W and Gloerich, A B M and de Vries, G and Brookhuis, K A and O'Hanlon, J F},
journal = {Alcohol, Drugs and Driving},
number = {2},
pages = {65--71},
title = {{The relationship between drivers' blood alcohol concentration (BAC) and actual driving performance during high speed travel}},
volume = {3},
year = {1987}
}

@techreport{euroncap2026driverengagement,
address = {Leuven, Belgium},
author = {{Euro NCAP}},
institution = {Euro NCAP},
month = {jul},
number = {Version 1.2},
title = {{Safe Driving: Driver Engagement - Protocol}},
type = {Assessment Protocol},
url = {https://cdn.euroncap.com/cars/assets/Euro_NCAP_Protocol_Safe_Driving_Driver_Engagement_v1_2_ebce03a443.pdf},
year = {2026}
}

@inproceedings{Ahlstrom2025,
author = {Ahlstr{\"{o}}m, Christer and Zemblys, Raimondas and Fin{\'{e}}r, Svitlana and Anund, Anna},
booktitle = {2025 47th Annual International Conference of the IEEE Engineering in Medicine and Biology Society (EMBC)},
doi = {10.1109/EMBC58623.2025.11254581},
isbn = {979-8-3315-8618-8},
month = {jul},
pages = {1--6},
publisher = {IEEE},
title = {{The Combined Effect of Alcohol and Sleepiness on Eye Tracking Features: Implications for Driver Monitoring Systems}},
url = {https://ieeexplore.ieee.org/document/11254581/},
year = {2025}
}

@book{vansintjan_2007,
address = {Edinburgh},
author = {{Van Sint Jan}, Serge},
isbn = {978-0443103179},
publisher = {Churchill Livingstone},
title = {{Color Atlas of Skeletal Landmark Definitions: Guidelines for Reproducible Manual and Virtual Palpations}},
year = {2007}
}

@article{Pearson1999,
author = {Pearson, P and Timney, B},
doi = {10.15288/jsa.1999.60.879},
issn = {0096-882X},
journal = {Journal of Studies on Alcohol},
language = {eng},
month = {nov},
number = {6},
pages = {879--883},
pmid = {10606502},
title = {{Differential effects of alcohol on rod and cone temporal processing.}},
url = {https://www.jsad.com/doi/10.15288/jsa.1999.60.879},
volume = {60},
year = {1999}
}

@article{Andersson2023,
author = {Andersson, Jan and Patten, Christopher and {Wall{\'{e}}n Warner}, Henriette and Anders{\'{e}}rs, Caroline and Ahlstr{\"{o}}m, Christer and Ceci, Ruggero and Jakobsson, Liza},
doi = {10.55329/prpa1909},
issn = {2004-3082},
journal = {Traffic Safety Research},
month = {may},
number = {2020},
pages = {000028},
title = {{Bicycling during alcohol intoxication}},
url = {https://tsr.international/TSR/article/view/24901},
volume = {4},
year = {2023}
}

@article{Zube2022,
author = {Zube, Katharina and Daldrup, Thomas and Lau, Michael and Maatz, R{\"{u}}diger and Tank, Anne and Steiner, Irina and Schwender, Holger and Hartung, Benno},
doi = {10.1007/s00414-022-02792-3},
isbn = {0123456789},
issn = {14371596},
journal = {International Journal of Legal Medicine},
number = {5},
pages = {1281--1290},
pmid = {35220469},
publisher = {Springer Berlin Heidelberg},
title = {{E-scooter driving under the acute influence of alcohol—a real-driving fitness study}},
url = {https://doi.org/10.1007/s00414-022-02792-3},
volume = {136},
year = {2022}
}

@article{Comley2020,
address = {Comley, R. Edward: School of Psychology, Faculty of Health and Medical Sciences, The University of Adelaide, Level 5, Hughes Building, North Terrace Campus, Adelaide, SA, Australia, 5000, ross.comley@adelaide.edu.au},
author = {Comley, R Edward and Dry, Matthew J},
doi = {10.1037/pha0000352},
isbn = {1936-2293(Electronic),1064-1297(Print)},
issn = {1936-2293},
journal = {Experimental and Clinical Psychopharmacology},
month = {dec},
number = {6},
pages = {659--668},
publisher = {American Psychological Association},
title = {{Acute tolerance to alcohol-induced impairment in cognitive performance.}},
url = {https://doi.apa.org/doi/10.1037/pha0000352},
volume = {28},
year = {2020}
}

@article{Andersers2024,
author = {Anders{\'{e}}rs, Caroline and Andresson, Jan and {Wall{\'{e}}n Warner}, Henriette},
doi = {10.55329/ysle6374},
issn = {2004-3082},
journal = {Traffic Safety Research},
month = {feb},
pages = {e000044},
title = {{The importance of individual characteristics on bicycle performance during alcohol intoxication}},
url = {https://tsr.international/TSR/article/view/26052},
volume = {6},
year = {2024}
}

@phdthesis{Zube2024,
author = {Zube, Katharina},
school = {Heinrich-Heine-Universit{\"{a}}t D{\"{u}}sseldorf},
title = {{Auswirkung von Alkoholeinfluss auf die Fahrsicherheit von E-Scooter-Fahrenden}},
year = {2024}
}

@phdthesis{Modig2013,
author = {Modig, Fredrik},
isbn = {9789187189937},
pages = {18},
title = {{Effects of acute alcohol intoxication on human sensory orientation and postural control}},
year = {2013},
school = {Lund University}
}

@article{Zube2023,
author = {Zube, Katharina and Lau, Michael and Daldrup, Thomas and Bruch, Gina Maria and Tank, Anne and Hartung, Benno},
doi = {10.1007/s00414-022-02920-z},
isbn = {0041402202920},
issn = {14371596},
journal = {International Journal of Legal Medicine},
number = {2},
pages = {537--543},
pmid = {36437382},
publisher = {Springer Berlin Heidelberg},
title = {{The “Mellanby effect” in alcoholised e-scooter drivers}},
url = {https://doi.org/10.1007/s00414-022-02920-z},
volume = {137},
year = {2023}
}

@misc{evz2025escooter,
author = {{European Consumer Centre Germany}},
month = {apr},
title = {{Country Overview: E-scooter Regulations in Europe}},
url = {https://www.evz.de/en/travelling-motor-vehicles/e-mobility/two-wheelers/e-scooter-regulations.html},
year = {2025}
}

@article{Liu2025a,
author = {Liu, Jenny and Rajevic, Alexandra and von Arbin, Philip and {\"{A}}ngeby, Kristian},
doi = {10.1186/s13049-025-01427-x},
isbn = {1304902501},
issn = {17577241},
journal = {Scandinavian Journal of Trauma, Resuscitation and Emergency Medicine},
number = {1},
pages = {1--11},
pmid = {40598297},
title = {{Alcohol and electric scooter injuries in an emergency department: a prospective observational study}},
volume = {33},
year = {2025}
}

@article{tyson2021dose,
author = {Tyson, Terence L and Feick, Nathan H and Cravalho, Patrick F and Flynn‐Evans, Erin E. and Stone, Leland S},
doi = {10.1113/JP280395},
issn = {0022-3751},
journal = {The Journal of Physiology},
month = {feb},
number = {4},
pages = {1225--1242},
title = {{Dose‐dependent sensorimotor impairment in human ocular tracking after acute low‐dose alcohol administration}},
url = {https://physoc.onlinelibrary.wiley.com/doi/10.1113/JP280395},
volume = {599},
year = {2021}
}

@article{10.1001/jamanetworkopen.2023.41194,
author = {Pakarinen, Oskari and Kobylin, Arja and Harjola, Veli-Pekka and Castr{\'{e}}n, Maaret and Vasara, Henri},
doi = {10.1001/jamanetworkopen.2023.41194},
issn = {2574-3805},
journal = {JAMA Network Open},
month = {nov},
number = {11},
pages = {e2341194},
title = {{Speed and Nighttime Usage Restrictions and the Incidence of Shared Electric Scooter Injuries}},
url = {https://doi.org/10.1001/jamanetworkopen.2023.41194 https://jamanetwork.com/journals/jamanetworkopen/fullarticle/2811319},
volume = {6},
year = {2023}
}

@article{Pai2025,
author = {Pai, Rahul Rajendra and Dozza, Marco},
doi = {10.1016/j.aap.2024.107839},
issn = {00014575},
journal = {Accident Analysis and Prevention},
number = {June 2024},
pages = {107839},
publisher = {Elsevier Ltd},
title = {{Understanding factors influencing e-scooterist crash risk: A naturalistic study of rental e-scooters in an urban area}},
url = {https://doi.org/10.1016/j.aap.2024.107839},
volume = {209},
year = {2025}
}

@misc{transportstyrelsen2026,
author = {Transportstyrelsen},
howpublished = {\url{https://transportstyrelsen.se}},
title = {{Elsparkcykel}},
year = {2026}
}

@article{Capretto2022,
author = {Capretto, Tom{\'{a}}s and Piho, Camen and Kumar, Ravin and Westfall, Jacob and Yarkoni, Tal and Martin, Osvaldo A},
doi = {10.18637/jss.v103.i15},
journal = {Journal of Statistical Software},
number = {15},
pages = {1--29},
title = {{Bambi: A Simple Interface for Fitting Bayesian Linear Models in Python}},
url = {https://www.jstatsoft.org/index.php/jss/article/view/v103i15},
volume = {103},
year = {2022}
}

@article{Pai2026,
author = {Pai, Rahul Rajendra and Fredriksson, Rikard and Dozza, Marco},
doi = {10.1016/j.jsr.2026.05.001},
issn = {00224375},
journal = {Journal of Safety Research},
month = {jun},
number = {January},
pages = {533--542},
pmid = {42297504},
publisher = {Elsevier Ltd},
title = {{Three modes, three profiles: Characterizing fatal crashes on e-scooters, e-bikes, and conventional bicycles in Sweden}},
url = {https://doi.org/10.1016/j.jsr.2026.05.001 https://linkinghub.elsevier.com/retrieve/pii/S0022437526000769},
volume = {97},
year = {2026}
}

@article{Hartung2015,
author = {Hartung, Benno and Mindiashvili, Nona and Maatz, R{\"{u}}diger and Schwender, Holger and Roth, Eckhard H. and Ritz-Timme, Stefanie and Moody, Justin and Malczyk, Axel and Daldrup, Thomas},
doi = {10.1007/s00414-014-1104-z},
issn = {14371596},
journal = {International Journal of Legal Medicine},
number = {3},
pages = {471--480},
pmid = {25428289},
title = {{Regarding the fitness to ride a bicycle under the acute influence of alcohol}},
volume = {129},
year = {2015}
}

@article{Liu2020,
author = {Liu, Danqian and Li, Weifu and Ma, Chenyan and Zheng, Weitong and Yao, Yuanyuan and Tso, Chak Foon and Zhong, Peng and Chen, Xi and Song, Jun Ho and Choi, Woochul and Paik, Se-Bum and Han, Hua and Dan, Yang},
doi = {10.1126/science.aaz0956},
issn = {0036-8075},
journal = {Science},
month = {jan},
number = {6476},
pages = {440--445},
title = {{A common hub for sleep and motor control in the substantia nigra}},
url = {https://www.science.org/doi/abs/10.1126/science.aaz0956 https://www.science.org/doi/10.1126/science.aaz0956},
volume = {367},
year = {2020}
}

@article{Andersson2024,
author = {Andersson, Jan and Warner, Henriette Wall{\'{e}}n and Andr{\'{e}}n, Peter},
doi = {10.55329/ymam9256},
issn = {20043082},
journal = {Traffic Safety Research},
title = {{Bicycling tasks relation to stability measures during alcohol intoxication}},
volume = {6},
year = {2024}
}

@article{Verster2011,
author = {Verster, Joris and Roth, Thomas},
doi = {10.2147/IJGM.S19639},
issn = {1178-7074},
journal = {International Journal of General Medicine},
month = {may},
pages = {359},
title = {{Standard operation procedures for conducting the on-the-road driving test, and measurement of the standard deviation of lateral position (SDLP)}},
url = {http://www.dovepress.com/standard-operation-procedures-for-conducting-the-on-the-road-driving-t-peer-reviewed-article-IJGM},
year = {2011}
}

@article{Seidl2000,
author = {Seidl, S and Jensen, U and Alt, A},
doi = {10.1007/s004140000154},
issn = {1437-1596},
journal = {International Journal of Legal Medicine},
number = {1},
pages = {71--77},
title = {{The calculation of blood ethanol concentrations in males and females}},
url = {https://doi.org/10.1007/s004140000154},
volume = {114},
year = {2000}
}

@article{Dozza2026,
author = {Dozza, Marco and Li, Tianyou and Bruzelius, Fredrik},
journal = {Transportation Research Part F: Traffic Psychology and Behaviour},
title = {{Riding simulators: What is the way forward?}},
year = {2026}
}

@misc{goteborg_overenskommelse_elsparkcyklar,
  author       = {{G{\"o}teborgs Stad}},
  title        = {{{\"O}verenskommelse om samverkan avseende elsparkcyklar}},
  year         = {2021},
  howpublished = {\url{https://goteborg.se/wps/wcm/connect/b80fe26f-6d64-4986-a443-c4dea53ee254/\%C3\%96verenskommelse\%2Bom\%2Bsamverkan\%2Bavseende\%2Belsparkcyklar\_G\%C3\%B6teborgs\%2BStad\%2BF\%C3\%B6retag\%2BX.pdf?MOD=AJPERES}},
  note         = {Active municipal cooperation agreement specifying a 6 km/h speed limit in pedestrian zones; accessed 2026-11-21}
}

@article{Kovacsova2016,
author = {Kov{\'{a}}csov{\'{a}}, N. and de Winter, J. C.F. and Schwab, A. L. and Christoph, M. and Twisk, D. A.M. and Hagenzieker, M. P.},
doi = {10.1016/j.trf.2016.06.018},
issn = {13698478},
journal = {Transportation Research Part F: Traffic Psychology and Behaviour},
pages = {28--43},
title = {{Riding performance on a conventional bicycle and a pedelec in low speed exercises: Objective and subjective evaluation of middle-aged and older persons}},
volume = {42},
year = {2016}
}

@article{Plawecki2018,
author = {Plawecki, Martin Henry and Koskie, Sarah and Kosobud, Ann and Justiss, Michael D and O'Connor, Sean},
doi = {10.1016/j.pbb.2018.05.009},
issn = {00913057},
journal = {Pharmacology Biochemistry and Behavior},
language = {eng},
month = {dec},
pages = {62--68},
pmid = {29879407},
title = {{Alcohol intoxication progressively impairs drivers' capacity to detect important environmental stimuli}},
url = {https://linkinghub.elsevier.com/retrieve/pii/S0091305718300959},
volume = {175},
year = {2018}
}

@article{Davis2001,
author = {Davis, Kathleen M and Wu, Jang-Yen},
doi = {10.1007/BF02255966},
issn = {1021-7770},
journal = {Journal of Biomedical Science},
language = {eng},
month = {jan},
number = {1},
pages = {7--19},
pmid = {11173971},
title = {{Role of glutamatergic and GABAergic systems in alcoholism}},
url = {http://link.springer.com/10.1007/BF02255966},
volume = {8},
year = {2001}
}

@article{Andersson2023a,
author = {Andersson, Olle and Dj{\"{a}}rv, Therese},
doi = {10.1038/s41598-023-32857-1},
issn = {2045-2322},
journal = {Scientific Reports},
month = {apr},
number = {1},
pages = {5946},
title = {{Electric scooter accidents leading to emergency department visits: influence of alcohol and outcomes in Stockholm, Sweden}},
url = {https://doi.org/10.1038/s41598-023-32857-1 https://www.nature.com/articles/s41598-023-32857-1},
volume = {13},
year = {2023}
}

\pagebreak
\appendix
\section{Appendix}\label{appendix}

\setcounter{figure}{0}
\setcounter{table}{0}
\renewcommand{\thefigure}{A\arabic{figure}}
\renewcommand{\thetable}{A\arabic{table}}
\renewcommand{\theHfigure}{A\arabic{figure}}
\renewcommand{\theHtable}{A\arabic{table}}

\begin{figure}[htbp]
\centering
\includegraphics[width=1.0\linewidth]{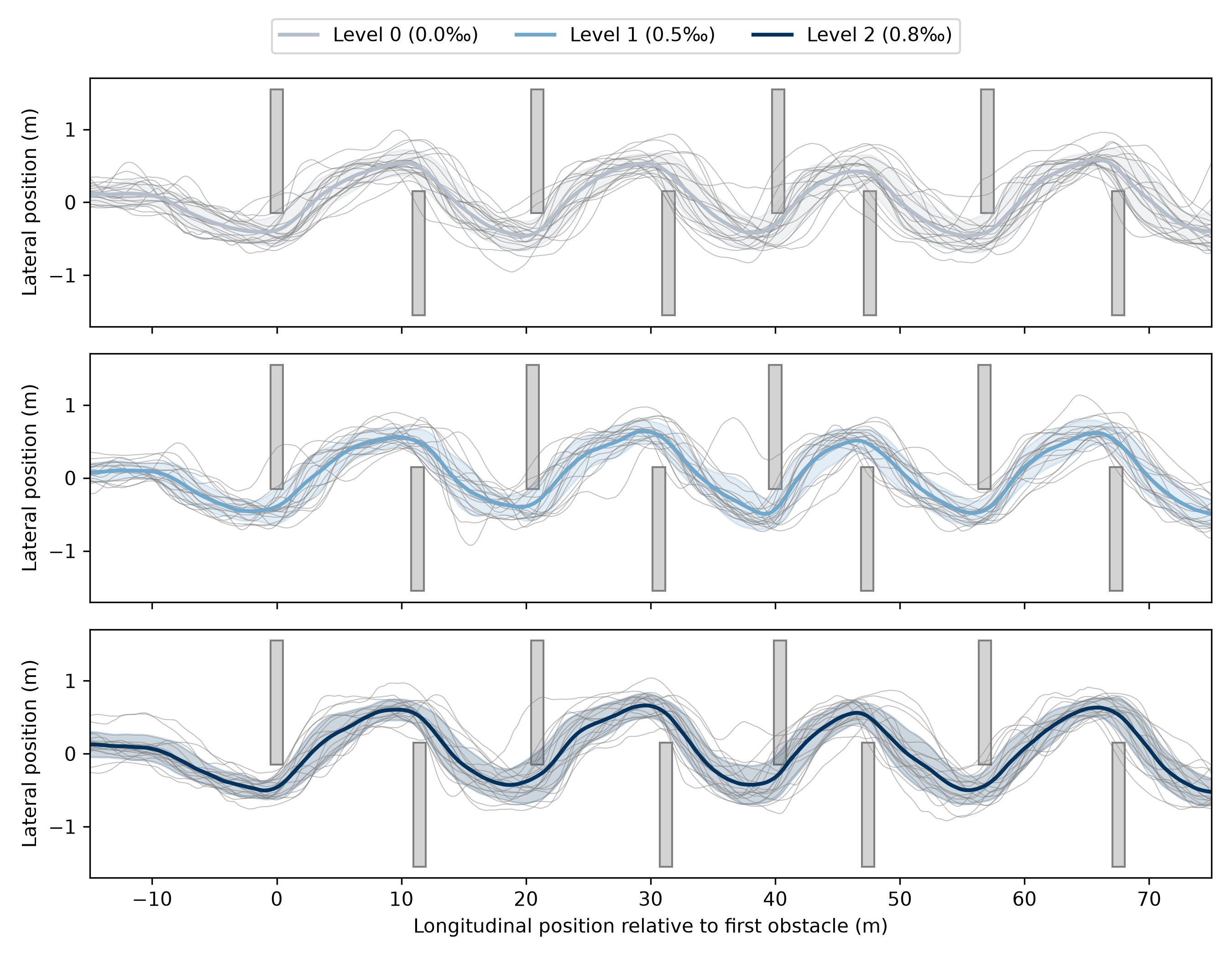}
\caption{E-scooter virtual trajectories for the obstacle-avoidance task at 6 km/h at different target blood alcohol concentration levels.}
\label{fig:trajectories-low}
\end{figure}

\begin{figure}[htbp]
\centering
\includegraphics[width=1.0\linewidth]{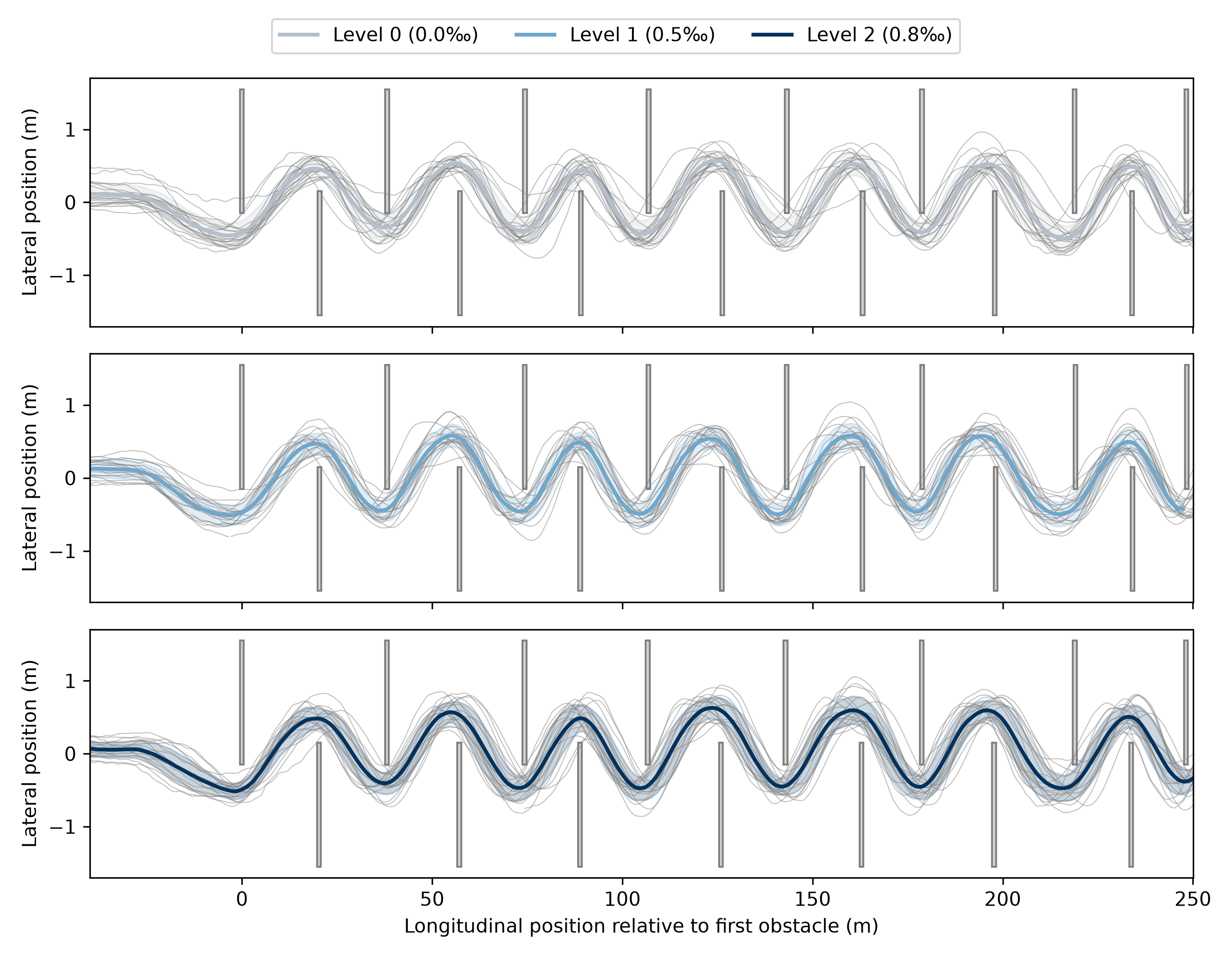}
\caption{E-scooter virtual trajectories for the obstacle-avoidance task at 20 km/h at different target blood alcohol concentration levels.}
\label{fig:trajectories-high}
\end{figure}

\end{document}